\documentclass{article}

\usepackage{amsmath,amssymb}
\usepackage[numbers,sort&compress]{natbib}
\usepackage{bbm}
\usepackage[paper=a4paper,text={17cm,24cm},centering]{geometry}
\usepackage{graphicx}
\usepackage{physics}

\usepackage{tikz}

\numberwithin{equation}{section}

\usetikzlibrary{arrows.meta,arrows}

\usepackage{authblk}
\usepackage{titlesec}
\titleformat{\paragraph}[block]{\normalfont\normalsize\bfseries}{\theparagraph}{1em}{}
\usepackage{hyperref}

\def\be{\begin{equation}}
\def\ee{\end{equation}}
\newcommand{\ind}[1]{{\mathbbm 1}_{\left\{#1\right\}}}
\newcommand{\E}{{\mathbbm E}}
\newcommand{\Proba}{{\mathbbm P}}

\title{Distribution of the number of particles far behind the leader of branching Brownian motion clusters}
\author[1]{Florian Cougoulic}
\author[1]{Jan Ferdyan}
\author[1]{Leszek Motyka}
\author[2,1]{Stéphane Munier}
\author[1]{Mariusz Sadzikowski}
\affil[1]{\it\normalsize Institute of Theoretical Physics, Jagiellonian University, ul.~{\L}ojasiewicza 11, 30-348 Kraków, Poland}
\affil[2]{\it\normalsize CPHT, CNRS, École polytechnique, Institut Polytechnique de Paris, Palaiseau, France}
\date{}

\begin{document}

\maketitle

\begin{abstract}
At large times, the particles of a branching Brownian motion seen from the mean
position of the rightmost one form a randomly shifted decorated Poisson point
process: the local leaders are Poisson distributed, and each of them carries an
independent random cluster of particles. Mueller and Munier predicted, from an
analysis of the FKPP equation, that the number of particles of a cluster within
a distance $\Delta$ of its leader is typically of order
$e^{\sqrt{2}\Delta-\zeta\Delta^{2/3}}$, much smaller than its mean, where
$\zeta$ is a number of order unity. Le, Mueller and Munier then recovered this
form in a stochastic picture in which the cluster is made of subtrees branching
off the ancestral line of its leader, whose distance to the mean position of the
rightmost particle is a three-dimensional Bessel process; they found that the
coefficient $\zeta$ fluctuates from one cluster to the other, and proposed a
distribution for it, determined by an approximation that keeps only the
fluctuations of the Bessel process at a fixed time. Hartung, Louidor and Wu
proved this scaling rigorously, and showed that $\zeta$ is the infimum over
$s>0$ of $\sqrt{2}\,B_s+1/(2s)$, where $B$ is a three-dimensional Bessel process
starting at $0$; they noted that its distribution differs from the proposed one,
but did not compute it. Here we determine it exactly. Using the invariance of
the Bessel process under time inversion, we map $\Proba(\zeta>m)$ onto the
Euclidean propagator of a quantum particle in a linear potential bounded by a
hard wall, which we solve with Airy functions. We then derive the small-$m$
behavior of the density, $\sqrt{2m/\pi}$, together with its first correction,
and the large-$m$ tail, $\exp(-m^3/12-2^{-2/3}|z_1|\,m)$ up to a polynomial
prefactor, where $z_1$ is the first zero of the Airy function. Monte Carlo
simulations confirm these results.
\end{abstract}

\section{Introduction}
\label{sec:intro}

Branching Brownian motion (BBM)~\cite{INW1968} is one of the simplest stochastic processes in
which particles diffuse and multiply by branching, which we take to be binary. It appears in contexts as diverse
as population dynamics, reaction-diffusion systems, and the high-energy evolution
of hadronic states in quantum chromodynamics, which originally motivated our
interest in it~\cite{Mueller1994,MunierPeschanski2003,AngelopoulouLeMunier2025}.
We consider it in one dimension: the particles move on the real line, and evolve
continuously in a variable that we call time.
It is characterized by two parameters: the diffusion constant, which we set to
$1/2$ (each particle performs a standard Brownian motion), and the rate at which
a particle splits into two, which we set to $1$. The statistics of its
extremes have been studied for a long time by physicists and mathematicians
alike. The position of the rightmost particle, namely the largest of the
particle positions, at a large time $t$ is
$\sqrt{2}\,t-\frac{3}{2\sqrt{2}}\ln t$ up to fluctuations of order
unity~\cite{Bramson1983,LalleySellke1987}. Seen from the mean position of the
rightmost particle, the whole set of particles converges, at large times, to a
randomly shifted decorated Poisson point process~\cite{ABBS2013,ABK2013}: the
local leaders are distributed as a Poisson process with an exponential
intensity, shifted by a common random amount, and each of them carries an
independent copy of a random point process, called the \emph{cluster}, or
\emph{decoration}, which records the positions of the particles of its family
relative to the leader.

The cluster has a rich random structure. The mean number of its particles
within a distance $\Delta$ of its leader grows like $e^{\sqrt{2}\Delta}$ at large
$\Delta$~\cite{CHL2019}, but this mean is dominated by rare, atypically
populated clusters~\cite{CHL2021,HLW2026}, and the typical number of particles is much
smaller. From an analysis of the Fisher-Kolmogorov-Petrovsky-Piscounov (FKPP)
equation~\cite{Fisher1937,KPP1937}, it was predicted in
Ref.~\cite{MuellerMunier2020} that, in the tip of a BBM conditioned to extend far
ahead of its expected position (a conditioning which isolates a cluster), the
logarithm of the number of particles typically reads $\sqrt{2}\Delta-\zeta\,\Delta^{2/3}$ up to subleading terms,
where $\zeta$ is a constant of order unity.
In Ref.~\cite{LMM2022}, this
form was recovered from a stochastic picture in which the cluster is generated by subtrees
branching off the ancestral line of the leader (the ``spine''), whose distance
to the mean position of the rightmost particle is, at large times, described by a three-dimensional Bessel
process. The coefficient of $\Delta^{2/3}$ was found to fluctuate from one
realization to the other; an expression for its distribution was proposed, and
the constant $\zeta$ was identified with its median.
The scaling of the logarithm of the number of particles with $\Delta^{2/3}$ was
checked numerically in Ref.~\cite{Hofer2023} (see also Ref.~\cite{LMM2020arXiv}), for $\Delta$ between $20$ and $100$, on a
discretized version of the BBM, the tips of which were generated with the
algorithm of Ref.~\cite{BLMM2020}. The distribution of the coefficient of
$\Delta^{2/3}$ was found to have qualitatively the same shape as the one predicted
in Ref.~\cite{LMM2022}, but shifted by about $-1.5$.

Hartung, Louidor and Wu have since proven rigorously that the logarithm of the
number of particles has this form, and identified the limiting distribution of
the coefficient of $\Delta^{2/3}$~\cite{HLW2026}: for the cluster
$\mathcal{C}$ of the BBM, the number $\mathcal{C}([-\Delta,0])$ of its particles
within a distance $\Delta$ of its leader is such that
$[\ln\mathcal{C}([-\Delta,0])-\sqrt{2}\Delta]/\Delta^{2/3}$
converges in distribution to $-\zeta$, with
\be
\zeta\equiv\inf_{s>0}\left(\sqrt{2}\,B_s+\frac{1}{2s}\right),
\label{eq:zeta-HLW}
\ee
where $B$ is a three-dimensional Bessel process starting at $0$, defined as the
norm of a three-dimensional Brownian motion started at the origin (it is denoted
by $Y$ in Ref.~\cite{HLW2026}).
They also pointed out that the distribution of $\zeta$ differs from the one
proposed in Ref.~\cite{LMM2022}, but they did not compute it.
Throughout this paper, $\zeta$ denotes this random variable; the constant
$\zeta$ of Refs.~\cite{MuellerMunier2020,LMM2022} corresponds to its median (the
numerical value given in Ref.~\cite{LMM2022} being the median of the
distribution proposed there).

\begin{figure}[tbp]
    \centering
    \input{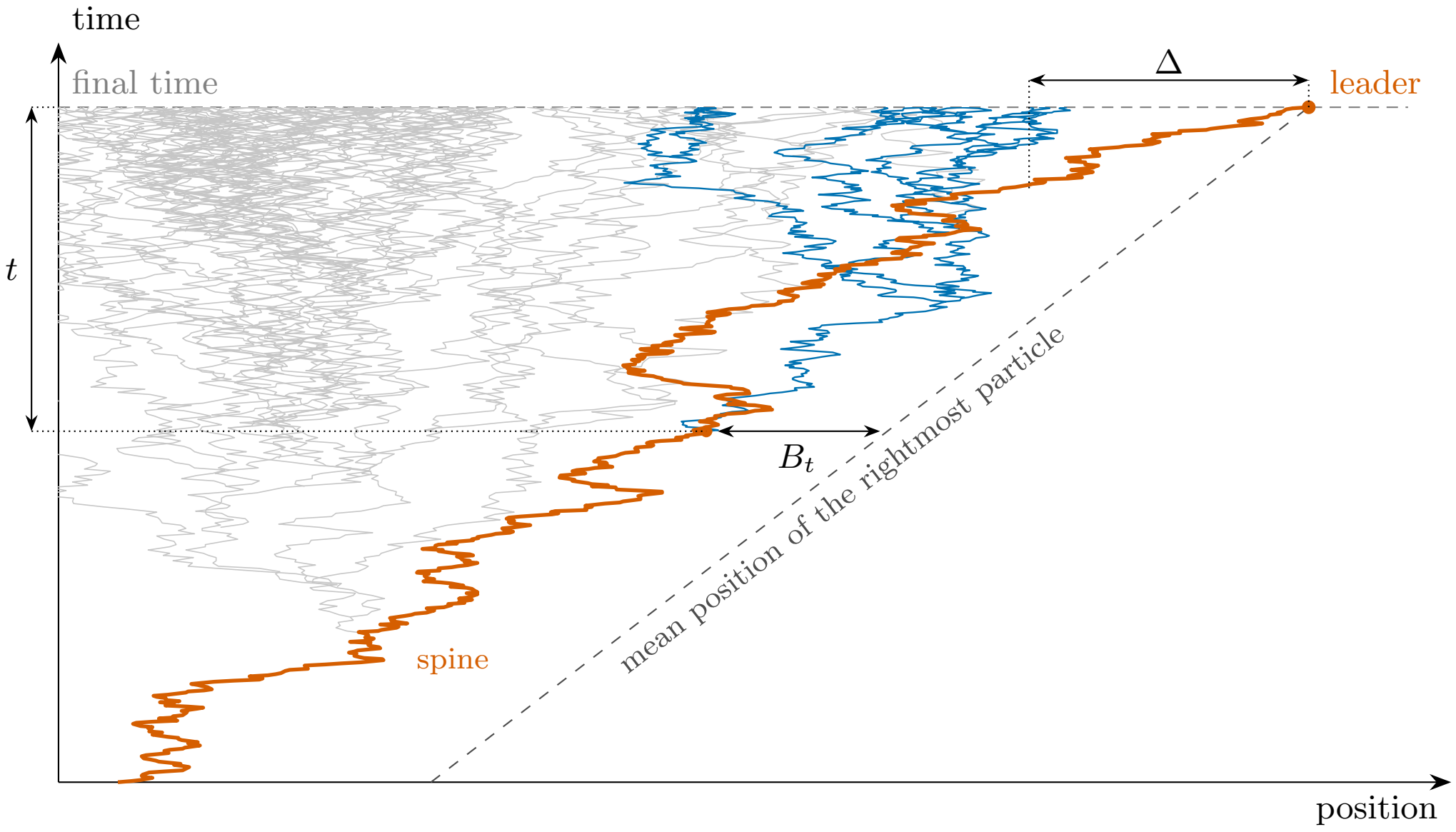}
    \caption{Schematic picture of the spine description of a cluster. Thick
    line: the spine, namely the ancestral line of the leader. Its distance $B_t$
    to the mean position of the rightmost particle (dashed line), at the time
    $t$ before the final time, is a three-dimensional Bessel process starting
    at $0$. Thin blue lines: the subtree that branches off the spine at the
    time $t$ before the final time; it contributes to $N(\Delta)$ through the
    particles it places, at the final time, at a distance $\Delta$ behind the
    leader (dotted line). Grey lines: other subtrees. The paths are sampled
    from a Bessel process and from branching Brownian motions, for
    illustration.}
    \label{fig:spine}
\end{figure}

The random variable $\zeta$ arises naturally in the spine picture of
Ref.~\cite{LMM2022}, in which the number of particles at a distance $\Delta$
behind the leader reduces to the random variable (see Appendix~\ref{app:derivation-N})
\be
N(\Delta)\equiv e^{\sqrt{2}\Delta}\int_0^\infty dt\,
\exp\left(-\sqrt{2}B_t-\frac{\Delta^2}{2t}\right),
\label{eq:def-N}
\ee
where $B$ is, as above, a three-dimensional Bessel process starting at $0$.
Here, $t$ is the time that separates the branching of a subtree off the spine
from the final time, at which the particles are observed (see Fig.~\ref{fig:spine}); $B_t$ is the distance
of the spine to the mean position of the rightmost particle at the time $t$
before the final time; and the integrand is the typical number of particles that
this subtree places, at the final time, at a distance $\Delta$ behind the leader. The random
variable $N(\Delta)$ retains all the terms that contribute to the logarithm of
the number of particles at order $\Delta^{2/3}$ (compare with Eq.~(1.46) of
Ref.~\cite{HLW2026}); the terms it leaves out, namely algebraic prefactors, the
discreteness of the branching events, and a term of order $\Delta^{1/3}$ in the
exponent, do not affect the limiting distribution.
The random variable $N(\Delta)$ belongs to the class of exponential functionals
of diffusion processes, whose distributions are known exactly in many
cases~\cite{CMY1998,Yor2001}. Most of these exact results
exploit the time-homogeneity of the exponent, which is broken here by the term
$\Delta^2/(2t)$. At large $\Delta$, however, the problem simplifies, since only
the infimum of the exponent matters, as we now show.
Changing the integration variable as $t=\Delta^{4/3}s$, and using the scaling
property of the Bessel process, namely the fact that
$(\Delta^{-2/3}B_{\Delta^{4/3}s})_{s\geq0}$ has the same law as
$(B_s)_{s\geq0}$, we see that $N(\Delta)$ has the same distribution as
\be
\Delta^{4/3}\,e^{\sqrt{2}\Delta}\int_0^\infty ds\,
\exp\left[-\Delta^{2/3}\left(\sqrt{2}\,B_s+\frac{1}{2s}\right)\right].
\label{eq:def-N-1}
\ee
For a given realization of $B$, this integral is dominated at large $\Delta$
by the vicinity of the minimum of $\sqrt{2}\,B_s+1/(2s)$, which is precisely the random
variable $\zeta$ defined in Eq.~\eqref{eq:zeta-HLW}. Hence
$[\ln N(\Delta)-\sqrt{2}\Delta]/\Delta^{2/3}$ converges in distribution to
$-\zeta$, which we write as
\be
\ln N(\Delta)=\sqrt{2}\Delta-\Delta^{2/3}\zeta+o(\Delta^{2/3}).
\label{eq:sp}
\ee
Actually, $N(\Delta)$ is expected to differ from
$e^{\sqrt{2}\Delta-\Delta^{2/3}\zeta}$ only by a random factor of order unity;
see Appendix~\ref{app:saddle-prefactor}.
For the BBM itself, the validity of this saddle-point evaluation at order
$\Delta^{2/3}$ is precisely what is established in Ref.~\cite{HLW2026} (see
Prop.~4.3 therein).

The origin of the discrepancy with the distribution proposed in
Ref.~\cite{LMM2022} can now be stated simply. There, the integral in
Eq.~\eqref{eq:def-N} was evaluated by a saddle point, the rescaled position of
the spine, $B_t/\sqrt{t}$, being treated as constant near the saddle point, and
eventually assigned its distribution at a fixed time; in effect, the trajectory
of the spine was replaced by a curve proportional to $\sqrt{t}$, with a random
prefactor distributed as $B_1$. But the saddle point is selected by the trajectory itself: it sits
preferentially at times at which the Bessel process is atypically small, where
its value is not distributed as at a fixed time. The relevant random variable
is the infimum over time of the full, fluctuating trajectory, as in
Eq.~\eqref{eq:zeta-HLW}.

The purpose of the present paper is to determine the distribution of $\zeta$
exactly. Its computation is a persistence problem: $\zeta$
exceeds $m$ if and only if the process $\sqrt{2}\,B_s$ stays above the
curve $m-1/(2s)$ at all times. An approximate version of this problem, in which
the curve is replaced by a single step, was solved in Ref.~\cite{Hofer2023}.
We show that the exact problem maps onto the Euclidean propagator of a quantum
particle in a linear potential bounded by a hard wall, which is solved with Airy
functions, as is familiar in problems involving Brownian motions and parabolic
boundaries~\cite{Groeneboom1989,MartinLof1998}. We obtain in this way two exact
expressions for the distribution of $\zeta$, from which its behaviors at small
and at large $m$ follow.

The paper is organized as follows. In Sec.~\ref{sec:formulation}, we use the invariance of the Bessel process
under time inversion to turn $\Proba(\zeta>m)$ into the probability that a
Bessel process stays above a parabola during a unit time interval; viewing the
Bessel process as a one-dimensional Brownian motion conditioned never to reach
the origin, we write this probability as a path integral, which becomes, in the
frame of the parabola, the propagator of a particle in a linear potential with a
hard wall. In Sec.~\ref{sec:asymptotics}, we derive the large-$m$ and small-$m$
asymptotics by semiclassical and perturbative methods. In Sec.~\ref{sec:exact}, we solve the
problem exactly, through the resolvent of the Hamiltonian of the particle and
the expansion of its propagator on the eigenstates, which are Airy functions;
we recover both
asymptotic regimes from the exact solution, and compute the next order of the
small-$m$ expansion. Sec.~\ref{sec:conclusion} contains our conclusions.
Appendix~\ref{app:prefactor} derives Eq.~\eqref{eq:def-N} from the formulas of Ref.~\cite{LMM2022} and discusses the prefactor left out in Eq.~\eqref{eq:sp},
Appendix~\ref{app:MC} describes our Monte Carlo procedure, and Appendix~\ref{app:numerics} details
the numerical method used to evaluate the exact formula.

\section{Exact path-integral formulation}
\label{sec:formulation}

The one-dimensional Brownian motion $W$ has two well-known invariance
properties~\cite{RevuzYor1999}: for any $c>0$, the rescaled process
$(\sqrt{c}\,W_{u/c})_{u\geq0}$ has the same law as $W$ (scaling), and so does the
time-inverted process $(u\,W_{1/u})_{u\geq0}$, set to $0$ at $u=0$ (time
inversion). They also hold for the three-dimensional Brownian motion $\vec W$,
whose components are independent one-dimensional Brownian motions, and hence for
its norm $B$: $(\sqrt{c}\,B_{u/c})_{u\geq0}$ and
$(u\,B_{1/u})_{u\geq0}$ are again three-dimensional Bessel processes starting at
$0$.

With $c=2$ in the first one, $(\sqrt{2}\,B_{t/2})_{t\geq0}$ is such a process.
Replacing $s$ by $t/2$ in Eq.~\eqref{eq:zeta-HLW}, we see that $\zeta$ has the
same distribution as $\inf_{t>0}(B_t+1/t)$.

\subsection{Survival problem}

We first turn the computation of $\Proba(\zeta>m)$ into a survival problem: we
express it as the probability that a three-dimensional Bessel process stays
above a moving boundary at all times and then, using the two invariance
properties above, as the probability that it stays above a parabola during a
unit time interval.

Almost surely, the function $t\mapsto B_t+1/t$ is continuous on $(0,+\infty)$
and tends to $+\infty$ both as $t\to0$, since $B_t\geq0$, and as $t\to+\infty$,
since a three-dimensional Bessel process escapes to infinity. Its
infimum is therefore attained, and it exceeds $m$ if and only if $B_t>b_m(t)$ at
every $t>0$, where
\be
b_m(t)\equiv m-\frac{1}{t}.
\ee
Hence the probability that the random variable $\zeta$ exceeds $m$ reads
\be
\Proba(\zeta>m)=\Proba_0^{\text{BES}_3}\left[\forall t\in(0,+\infty),\
X_t>b_m(t)\right].
\ee
Here and in the following, $X$ denotes a generic path whose law is specified by
a superscript on the probability or expectation symbol: under
$\Proba_0^{\text{BES}_3}$, $X$ is a three-dimensional Bessel process starting
at position $0$. In words, $\Proba(\zeta>m)$ is the probability that a three-dimensional
Bessel process stays above the moving boundary $b_m(t)$ at all times.

It is convenient to change the time variable, replacing $t$ by $1/(m\hat t)$.
The new variable $\hat t$ also spans $(0,+\infty)$, and the condition
$X_t>b_m(t)$ becomes
\be
X_{1/(m\hat t)}>m\left(1-\hat t\right).
\label{eq:condition-hat-t}
\ee
We define the process $\hat X$ by
\be
\hat X_{\hat t}\equiv\sqrt{m}\,\hat t\,X_{1/(m\hat t)},\qquad \hat X_0\equiv0.
\ee
Multiplying both sides of condition~\eqref{eq:condition-hat-t} by $\sqrt{m}\,\hat t>0$, we can write it as
$\hat X_{\hat t}>m^{3/2}\,\hat t(1-\hat t)$.

Under $\Proba_0^{\text{BES}_3}$, the process $\hat X$ is again a
three-dimensional Bessel process starting at $0$. Indeed,
$X'_u\equiv\sqrt{m}\,X_{u/m}$ is one by scaling, and
$\hat X_{\hat t}=\hat t\,X'_{1/\hat t}$ is then one by time inversion (see the
beginning of Sec.~\ref{sec:formulation}). Since $\hat X$ and $X$ have the same law, we may
rename $\hat X$ as $X$ and $\hat t$ as $t$, and we thus get
\be
\Proba(\zeta>m)=\Proba_0^{\text{BES}_3}\left[\forall t\in(0,+\infty),\
X_t>\hat b_m(t)\right],
\qquad
\hat b_m(t)\equiv m^{3/2}\,t(1-t).
\ee
In words, $\Proba(\zeta>m)$ is the probability that a three-dimensional Bessel
process starting at $0$ stays above the parabola $\hat b_m$. Since, almost
surely, $X_t>0$ for all $t>0$, while $\hat b_m(t)\leq0$ for $t\geq1$, the
condition is automatically satisfied for $t\geq1$. We eventually arrive at
\be
\Proba(\zeta>m)=\Proba_0^{\text{BES}_3}\left[\forall t\in(0,1),\
X_t>\hat b_m(t)\right]
=\E_0^{\text{BES}_3}\left(\ind{\forall t\in(0,1),\ X_t>\hat b_m(t)}\right),
\label{eq:survival}
\ee
where $\E_0^{\text{BES}_3}$ denotes the expectation, namely the average over the
realizations of the path $X$ under the law $\Proba_0^{\text{BES}_3}$, and where,
for a condition $C$ on the path, the indicator $\ind{C}$ equals $1$ if $C$ is
satisfied and $0$ otherwise. The second form thus writes the probability of an
event as the average of its indicator; it is the one we shall use in the
path-integral formulation below.

\subsection{Three-dimensional Bessel process as a conditioned one-dimensional Brownian motion}

The three-dimensional Bessel process starting at $x>0$ is, by definition, the
norm of a three-dimensional Brownian motion started at distance $x$ from the
origin. We now show that it is also a one-dimensional Brownian motion started at
$x$ and conditioned never to reach the origin. It is this second representation
that will lead to the path integral of Sec.~\ref{sec:path-integral}.

Let $\tau_0\equiv\inf\{s>0:X_s=0\}$ be the first time at which the path $X$
reaches the origin. A Brownian motion started at $x>0$ reaches the origin at
some finite time with probability one, so that the condition never to reach it
cannot be imposed directly. We instead condition the Brownian motion not to
reach the origin before a time $T$, an event of positive probability
$S(x,T)\equiv\Proba_x^{\text{BM}}(\tau_0>T)$, and then let $T\to\infty$. For a
bounded functional ${\cal O}[X_{[0,t]}]$ of the path on a fixed time interval
$[0,t]$, the expectation under the conditioned process, which we denote by a
superscript $\uparrow$, is thus defined as
\be
\E_x^{\uparrow}\big({\cal O}[X_{[0,t]}]\big)
\equiv\lim_{T\to\infty}\E_x^{\text{BM}}\big({\cal O}[X_{[0,t]}]\,\big|\,\tau_0>T\big)
=\lim_{T\to\infty}\frac{\E_x^{\text{BM}}\big({\cal O}[X_{[0,t]}]\,\ind{\tau_0>T}\big)}{S(x,T)},
\label{eq:def-conditioning}
\ee
where the second equality is the definition of the conditional expectation,
namely the average of ${\cal O}$ over the paths that satisfy the condition
$\tau_0>T$. In the numerator, we
write $\ind{\tau_0>T}$ as the product of $\ind{\tau_0>t}$ and of the indicator
that the path does not reach the origin between $t$ and $T$, and average the
latter over the paths after time $t$ at fixed $X_t$: by the Markov property, this
average is $S(X_t,T-t)$. Hence
\be
\E_x^{\uparrow}\big({\cal O}[X_{[0,t]}]\big)
=\lim_{T\to\infty}\frac{\E_x^{\text{BM}}\big({\cal O}[X_{[0,t]}]\,\ind{\tau_0>t}\,S(X_t,T-t)\big)}{S(x,T)}.
\label{eq:relation-BM-BES3}
\ee
The survival
probability is the integral over the final position of the propagator of the
Brownian motion absorbed at the origin,
$K^{\text{BM}}_{\text{abs}}(t;x_i,x_f)\equiv\E^{\text{BM}}_{x_i}\big(\delta(X_t-x_f)\,\ind{\tau_0>t}\big)$,
which is given by the method of images:
\be
K^{\text{BM}}_{\text{abs}}(t;x_i,x_f)
=\frac{e^{-(x_f-x_i)^2/(2t)}-e^{-(x_f+x_i)^2/(2t)}}{\sqrt{2\pi t}}
=\sqrt{\frac{2}{\pi t}}\,e^{-(x_i^2+x_f^2)/(2t)}\sinh\Big(\frac{x_ix_f}{t}\Big).
\label{eq:propagator-BM-abs}
\ee
In quantum-mechanical terms, $K^{\text{BM}}_{\text{abs}}$ is the imaginary-time
propagator of a free particle with a hard wall at the origin.
Integrating over $x_f>0$, we get
\be
S(x,T)=\int_0^\infty dx_f\,K^{\text{BM}}_{\text{abs}}(T;x,x_f)
=\mathrm{erf}\Big(\frac{x}{\sqrt{2T}}\Big)
\underset{T\to\infty}{\simeq}x\sqrt{\frac{2}{\pi T}},
\label{eq:survival-BM}
\ee
so that the ratio of survival probabilities in Eq.~\eqref{eq:relation-BM-BES3}
tends to $X_t/x$:\footnote{In the language of probability theory, Eq.~\eqref{eq:relation-BM-BES3-final}
states that the conditioned process is the Doob $h$-transform of the Brownian
motion killed at the origin~\cite{Doob1957}, with $h(x)=x$, the positive
harmonic function that vanishes at the origin.}
\be
\E_x^{\uparrow}\big({\cal O}[X_{[0,t]}]\big)
=\E_x^{\text{BM}}\Big(\frac{X_t}{x}\,{\cal O}[X_{[0,t]}]\,\ind{\tau_0>t}\Big).
\label{eq:relation-BM-BES3-final}
\ee

Applied to ${\cal O}[X_{[0,t]}]=g(X_t)$, for an arbitrary bounded function $g$, Eq.~\eqref{eq:relation-BM-BES3-final}
relates the propagator of the conditioned process to $K^{\text{BM}}_{\text{abs}}$;
formally, this amounts to taking ${\cal O}[X_{[0,t]}]=\delta(X_t-x_f)$. We get, for $x_i>0$,
\be
K^{\uparrow}(t;x_i,x_f)\equiv\E^{\uparrow}_{x_i}\big(\delta(X_t-x_f)\big)
=\frac{x_f}{x_i}\,K^{\text{BM}}_{\text{abs}}(t;x_i,x_f).
\label{eq:propagator-BES3}
\ee
This is also the transition density of the norm of a three-dimensional Brownian
motion started at distance $x_i$ from the origin: integrating the Gaussian density over the angles gives
\be
\frac{x_f^2}{(2\pi t)^{3/2}}\,e^{-(x_i^2+x_f^2)/(2t)}\int d\Omega\;e^{x_ix_f\cos\theta/t}
=\frac{x_f}{x_i}\,K^{\text{BM}}_{\text{abs}}(t;x_i,x_f).
\label{eq:angular-integral}
\ee
The two processes thus have the same transition density. Since both are Markov processes started at $x$,\footnote{The norm of the Brownian
motion is a Markov process because, by rotation invariance, its future depends on the
present position of the Brownian motion only through its distance to the origin, as
Eq.~\eqref{eq:angular-integral} shows. The conditioned process is one because, in
Eq.~\eqref{eq:relation-BM-BES3-final}, the weight $X_t/x$ is the product of the factors
$X_{t_k}/X_{t_{k-1}}$ over successive time intervals $[t_{k-1},t_k]$, with $t_0=0$ and $t_n=t$. By
Eq.~\eqref{eq:propagator-BES3}, multiplying the propagator $K^{\text{BM}}_{\text{abs}}$
of each interval by the corresponding factor gives $K^\uparrow$, so that the joint
density of $X_{t_1},\dots,X_{t_n}$ is a product of factors $K^\uparrow$, one per interval.}
they have the same law: $\E_x^{\uparrow}=\E_x^{\text{BES}_3}$, and $K^{\uparrow}=K^{\text{BES}_3}$. We use the latter notation from now on.

We shall need the Bessel process started at the origin. It is the limit $x\to0$
of the Bessel process started at $x$: both are norms of three-dimensional Brownian
motions whose starting points are at a distance $x$ from each other, so that their
paths differ by at most $x$ at all times. By Eq.~\eqref{eq:relation-BM-BES3-final},
the expectation under the process started at $x$ is $f(x)/x$, where
$f(x)\equiv\E_x^{\text{BM}}\big(X_t\,{\cal O}[X_{[0,t]}]\,\ind{\tau_0>t}\big)$.
This function vanishes at $x=0$, since a Brownian motion started at the origin
returns to it at arbitrarily small positive times, so that $\tau_0=0$ almost
surely~\cite{RevuzYor1999}. The limit of $f(x)/x$ is therefore the derivative of $f$ at the origin:
\be
\E_0^{\text{BES}_3}\big({\cal O}[X_{[0,t]}]\big)
=\lim_{x\to0}\E_x^{\text{BES}_3}\big({\cal O}[X_{[0,t]}]\big)
=\lim_{x\to0}\frac{f(x)}{x}
=\left.\partial_x\E_x^{\text{BM}}\big(X_t\,{\cal O}[X_{[0,t]}]\,\ind{\tau_0>t}\big)\right|_{x=0}.
\label{eq:relation-BM-BES3-zero}
\ee
Taking, as before Eq.~\eqref{eq:propagator-BES3}, ${\cal O}[X_{[0,t]}]=\delta(X_t-x_f)$, for which
$\E_0^{\text{BES}_3}\big({\cal O}[X_{[0,t]}]\big)=K^{\text{BES}_3}(t;0,x_f)$, we get from Eq.~\eqref{eq:relation-BM-BES3-zero} the
well-known density of the three-dimensional Bessel process started at the origin,
\be
K^{\text{BES}_3}(t;0,x_f)=x_f\left.\partial_{x_i}K^{\text{BM}}_{\text{abs}}(t;x_i,x_f)\right|_{x_i=0}
=\sqrt{\frac{2}{\pi}}\,\frac{x_f^2}{t^{3/2}}\,e^{-x_f^2/(2t)}.
\label{eq:Bessel-0-from-abs-BM}
\ee

\subsection{Path-integral representation}
\label{sec:path-integral}

The expectation of a functional ${\cal F}[X_{[0,t]}]$ of the Brownian path on $[0,t]$, such that $\E_x^{\text{BM}}\big(|{\cal F}[X_{[0,t]}]|\big)$ is finite, can be represented as a path integral~\cite[Secs.~2-4 and~12-6]{FeynmanHibbs1965} (see, e.g., Eq.~(27) of Ref.~\cite{Majumdar2005} for functionals of the form ${\exp}[-p\int_0^t ds\,U(X_s)]$):
\be
\E_x^{\text{BM}}\left({\cal F}\left[X_{[0,t]}\right]\right)
=\int_{-\infty}^{+\infty} dx_f \int_{z(0)=x}^{z(t)=x_f} {\cal D}z\,{\cal F}[z]\,\exp\left(-{\cal S}[z]\right),
\ee
where we have introduced the action
\be
{\cal S}[z]\equiv \int_0^t d{s}\,\frac{\dot z^2(s)}{2}.
\label{eq:definition-action}
\ee
Each path $z$ is thus weighted by $e^{-{\cal S}[z]}$, and the measure ${\cal D}z$ is normalized in such a way that, for ${\cal F}=1$, the path integral between fixed end points is the propagator $e^{-(x_f-x)^2/(2t)}/\sqrt{2\pi t}$ of the Brownian motion, namely the imaginary-time propagator of a free particle of unit mass.

We apply this representation to ${\cal F}[X_{[0,t]}]\equiv X_t\,{\cal O}[X_{[0,t]}]\,\ind{\tau_0>t}$, which appears in Eq.~\eqref{eq:relation-BM-BES3-zero}. Along a path $z$ going from $x$ to $x_f$, the factor $X_t$ is the final position $x_f$, and the indicator becomes $\ind{z>0}\equiv\ind{\forall s\in(0,t),\ z(s)>0}$, which restricts the integration to $x_f>0$. Taking the derivative with respect to $x$ inside the integral over $x_f$, we get the path-integral representation of the expectation under the Bessel measure:
\be
\E_0^{{\text{BES}}_3}\left({\cal O}\left[X_{[0,t]}\right]\right)
=
\int_0^\infty dx_f\,x_f\;\left.\partial_{x}\!\left[\int_{z(0)=x}^{z(t)=x_f}\!\!{\cal D}z\,{\cal O}[z]\,\ind{z>0}\,\exp\left(-{\cal S}[z]\right)\right]\right|_{x=0}.
\ee

We apply this representation, with $t=1$, to the observable of interest, namely the indicator ${\cal O}[X_{[0,1]}]=\ind{\forall t\in(0,1),\ X_t>\hat b_m(t)}$ of Eq.~\eqref{eq:survival}. Along a path $z$, it becomes $\ind{\forall t\in(0,1),\ z(t)>\hat b_m(t)}$, which makes the factor $\ind{z>0}$ redundant, since $\hat b_m\geq0$ on $[0,1]$. We then rescale $z$, replacing it by $z/\sqrt{h}$, together with the boundary values $x$ and $x_f$, where $h$ is a positive constant that we will choose later on; the Jacobian of $dx_f\,x_f\,\partial_x$ cancels against the rescaling of the propagator, so that no prefactor appears:
\begin{equation}
\Proba(\zeta>m)=\int_0^\infty dx_f\,x_f\;\left.\partial_{x}\!\left[\int_{z(0)=x}^{z(1)=x_f}\!\!{\cal D}z\;
\ind{z>\hat b_m \sqrt{h}}\;e^{-{\cal S}[z]/h}\right]\right|_{x=0},
\label{eq:first-path-integral}
\end{equation}
where $\ind{z>\hat b_m \sqrt{h}}\equiv \ind{\forall t\in(0,1),z(t)>\hat b_m(t)\sqrt{h}}$, and ${\cal S}[z]$ is the action~\eqref{eq:definition-action}, with $t=1$.
In Eq.~\eqref{eq:first-path-integral}, $h$ plays the role of the (reduced) Planck constant in quantum mechanics.

\subsection{Moving the barrier to zero}
\label{sec:barrier}

In this subsection, we map the path integral~\eqref{eq:first-path-integral} onto the propagator of a particle in a linear potential with a hard wall at the origin, which is the problem that we shall solve exactly in Sec.~\ref{sec:exact}. The formulation~\eqref{eq:first-path-integral} is already useful as it stands: the semiclassical analysis of Sec.~\ref{sec:large-m} starts from it. But its boundary condition $z>\hat b_m\sqrt{h}$ is awkward, because $\hat b_m$ depends non-linearly on time. Moving to the frame of the parabola trades this moving boundary for a fixed one at $0$, at the expense of a change of the action.

We define $\eta({s})$ such that $z({s})=\eta(s)+\hat b_m({s})\sqrt{h}$ on the interval $s\in[0,1]$. In terms of $\eta$, the action \eqref{eq:definition-action} reads
\be
{\cal S}[z]=\int_0^1\frac{\dot \eta^2(s)}{2}\,d{s}+\sqrt{h}\int_0^1\dot {\hat b}_m(s)\,\dot\eta(s)\,d{ s}+h\int_0^1\frac{\dot {\hat b}_m^2(s)}{2}\,d{s}.
\ee
Since $\hat b_m({s})$ has constant curvature $\ddot {\hat b}_m=-2m^{3/2}$, integrating $\dot {\hat b}_m\, \dot\eta$ by parts is exact:
\begin{equation}
\int_0^1\dot {\hat b}_m(s)\,\dot\eta(s)\,d{s}=\left[\dot {\hat b}_m(s)\,\eta(s)\right]_0^1-\int_0^1\ddot {\hat b}_m(s)\,\eta(s)\,d{s}
=-m^{3/2}\left[\eta(1)+\eta(0)\right]+2m^{3/2}\int_0^1\eta(s)\,d{s},
\end{equation}
using $\dot {\hat b}_m(0)=-\dot {\hat b}_m(1)=m^{3/2}$. Since $\hat b_m(0)=\hat b_m(1)=0$, the boundary conditions on $z$ transfer directly:
\be
\eta(0)=x,\ \eta(1)=x_f.
\ee
Together with $\int_0^1\dot {\hat b}_m^2/2\,d{s}=m^3/6$, this gives, for any path $z$
\begin{equation}
{{\cal S}[z]}=\frac{h\,m^3}{6}-\sqrt{h}\,m^{3/2}\left(x+x_f\right)+\int_0^1 d{s}\left(\frac{\dot\eta^2(s)}{2}+2m^{3/2}\sqrt{h}\,\eta(s)\right).
\end{equation}
 Moreover the constraint $z({s})>\hat b_m({s})\sqrt{h}$ becomes simply $\eta({s})>0$ for all ${s}\in(0,1)$, and the measure is invariant under this shift of the paths by a fixed function, ${\cal D}z={\cal D}\eta$. Consequently
\begin{equation}
\int_{z(0)=x}^{z(1)=x_f}\!\!{\cal D}z\;\ind{z>\hat b_m\sqrt{h}}\;e^{-{\cal S}[z]/h}
=e^{-m^3/6+m^{3/2}\left(x+x_f\right)/\sqrt{h}}\,\int_{\eta(0)=x}^{\eta(1)=x_f}\!\!{\cal D}\eta\;\ind{\eta>0}\;e^{-{\tilde{\cal S}[\eta]}/{h}},
\end{equation}
with
\be
\tilde {\cal S}[\eta]\equiv \int_0^1d{s}\left(\frac{\dot\eta^2(s)}{2}+2m^{3/2}\sqrt{h}\,\eta(s)\right).
\label{eq:shifted-action}
\ee
This is the action of a particle of unit mass in a linear potential
\be
V(\eta)\equiv 2m^{3/2}\sqrt{h}\,\eta.
\label{eq:potential}
\ee
Putting this expression back into Eq.~\eqref{eq:first-path-integral}, we get
\be
\Proba(\zeta>m)={e^{-m^3/6}}\int_0^\infty dx_f\,x_f
\,e^{m^{3/2}x_f/\sqrt{h}}\;\left.\partial_{x}\!\left[\int_{\eta(0)=x}^{\eta(1)=x_f}\!\!{\cal D}\eta\;\ind{\eta>0}\;e^{-{\tilde{\cal S}[\eta]}/{h}}
\right]\right|_{x=0}.
\label{eq:path-integral-final}
\ee
The factor $e^{m^{3/2}x/\sqrt h}$ has been dropped: since the path integral vanishes at $x=0$, the derivative $\partial_{x}$ acts only on it, and the exponential equals 1 there.

We shall use this expression with $h=1$ only, and set $\varepsilon\equiv m^{3/2}$. We denote by ${\cal K}_\varepsilon(t;x,x_f)$ the propagator, over a time interval $[0,t]$, of a particle of unit mass in the linear potential $V(\eta)=2\varepsilon\eta$, with an absorbing wall at the origin:
\be
{\cal K}_\varepsilon(t;x,x_f)\equiv\int_{\eta(0)=x}^{\eta(t)=x_f}\!\!{\cal D}\eta\;\ind{\eta>0}\;\exp\!\left[-\int_0^t ds\left(\frac{\dot\eta^2}{2}+2\varepsilon\,\eta\right)\right].
\label{eq:def-K-eps}
\ee
In terms of this propagator, Eq.~\eqref{eq:path-integral-final} reads
\be
\Proba(\zeta>m)=e^{-\varepsilon^2/6}\int_0^\infty dx_f\,x_f\,e^{\varepsilon x_f}\,\left.\partial_{x}\!\left[{\cal K}_\varepsilon(1;x,x_f)\right]\right|_{x=0}.
\label{eq:starting-expr-proba-small-m}
\ee
This problem can actually be solved exactly (see Sec.~\ref{sec:exact} below). We first derive its large-$m$ and small-$m$ asymptotics directly, by semiclassical and perturbative methods, respectively. These methods do not rely on the exact solvability, which hinges on the linearity of the potential~\eqref{eq:potential}. They also make the mechanisms at work in the two regimes apparent, as we shall see.

\section{Asymptotic regimes}
\label{sec:asymptotics}

We now derive the asymptotic behaviors of the survival probability $\Proba(\zeta>m)$ of Eq.~\eqref{eq:survival} at large and at small $m$. The two regimes call for different choices of the constant $h$ introduced in Eq.~\eqref{eq:first-path-integral}: at large $m$, we set $h=1/m^3$, so that $1/h=m^3$ is the large parameter of a semiclassical expansion; at small $m$, we set $h=1$, and the small parameter of the perturbative expansion is $\varepsilon=m^{3/2}$.

\subsection{Large-\texorpdfstring{$m$}{m} limit}
\label{sec:large-m}

We first focus on the limit $m\to\infty$. The parabola $\hat b_m$, of height of order $m^{3/2}$, is then far above the typical excursions of the Bessel process, which are of order unity over the unit time interval. Only rare paths, which rise high enough to stay above it during the whole interval, contribute to $\Proba(\zeta>m)$, which is therefore very small. We shall start with Eq.~\eqref{eq:first-path-integral} with the action defined in Eq.~\eqref{eq:definition-action}, and set $h=1/m^3$ therein.

\paragraph{Classical trajectory and action}

\begin{figure}[tbp]
    \centering
    \includegraphics{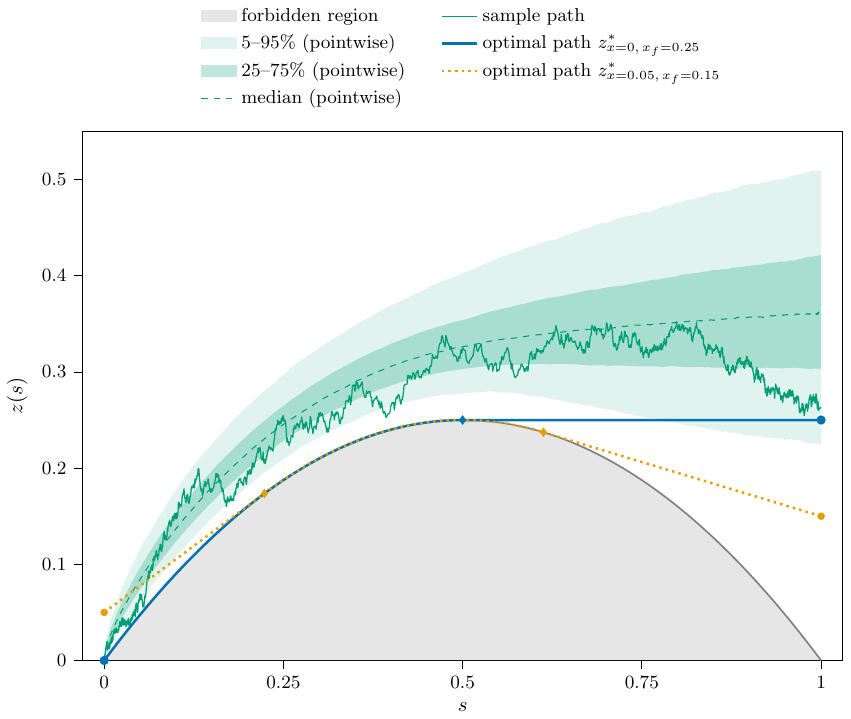}
    \caption{%
    Three-dimensional Bessel paths conditioned to stay above the parabola, in the
    rescaled variable $z(s)=X_s/m^{3/2}$, for $m=4$. The grey area below
    $s(1-s)$ is the forbidden region.
    Green bands: pointwise 5--95\% and 25--75\% quantiles of $z(s)$ (i.e.\ at
    fixed $s$), estimated from $10^4$ independent paths conditioned on $\zeta>m$;
    dashed line: pointwise median; solid green line: one such path.
    Blue and orange: optimal paths $z^\ast_{x,x_f}$ of the path integral for
    $(x,x_f)=(0,0.25)$ and $(0.05,0.15)$. They follow the parabola between the
    tangency points (diamonds) and are straight lines elsewhere.
    The path with $(x,x_f)=(0,0.25)$ is the large-$m$ saddle point: its action,
    $1/12$, gives the leading behavior~\eqref{eq:large-m-semiclassical}.
    At $m=4$, the conditioned paths stay well above it: at $s=1/2$, where every
    path must exceed $1/4$, the pointwise 5\% quantile is about $0.28$.
    Paths are simulated exactly on a grid of $8\times10^3$ points, with exact
    sampling of the minimum between grid points (Appendix~\ref{app:MC});
    the conditioning differs from conditioning on $\zeta>m$ by less than 1\% in
    total variation.}
    \label{fig:conditioned-paths}
\end{figure}

At leading order as $m\to\infty$, the path integral is dominated by the trajectory in the $(s,z)$ plane of minimal action joining $(0,x)$ (with $x$ eventually taken to 0) to $(1,x_f)$ while avoiding the region below the parabola, $\{z\le \hat b_m({s})/m^{3/2}\}$. The minimizer is the usual taut-string construction (which also minimizes the length): straight line, tangent arc along $\hat b_m$ and straight line, $C^1$ at the junctions; see Fig.~\ref{fig:conditioned-paths}.

The tangency point ${s}_1$ of the line through $(0,x)$ solves $\hat b_m(s_1)-{s}_1\,\dot{\hat b}_m(s_1)=m^{3/2}x$, i.e.
\begin{equation}
{s}_1=\sqrt{x},
\end{equation}
and, by the symmetry ${s}\mapsto1-{s}$ of $\hat b_m$, the tangency point ${s}_2$ from $(1,x_f)$ is
\begin{equation}
{s}_2=1-\sqrt{x_f}.
\end{equation}
The optimal path, valid for ${s}_1\leq{s}_2$ (equivalently $\sqrt{x}+\sqrt{x_f}\leq1$), reads
\begin{equation}
z_{x,x_f}^\ast({s})=
\begin{cases}
x+\big(1-2\sqrt{x}\big)\,{s}, & 0\le{s}\le{s}_1,\\[1ex]
{s}(1-{s}), & {s}_1\le{s}\le{s}_2,\\[1ex]
x_f+\big(1-2\sqrt{x_f}\big)(1-{s}), & {s}_2\le{s}\le 1,
\end{cases}
\end{equation}
and a direct integration of $[\dot z^\ast_{x,x_f}(s)]^2/2$ over the three pieces gives the closed-form classical action
\begin{equation}
{\cal S}[z^\ast_{x,x_f}]\equiv\int_0^1 d{s}\,\frac{\left[\dot z^{\ast}_{x,x_f}(s)\right]^2}{2}=\frac16-x-x_f+\frac43\left(x^{3/2}+x_f^{3/2}\right).
\label{eq:classical-action}
\end{equation}
This expression is manifestly symmetric under $x\leftrightarrow x_f$, as required by the symmetry of $\hat b_m$; it vanishes at $x=x_f=1/4$ (the vertex of the parabola, reached by the flat trajectory $z\equiv 1/4$), and reduces at $x=x_f=0$ to ${\cal S}[z^\ast_{0,0}]=\frac12\int_0^1 ds(1-2{s})^2=\frac16$, matching a direct computation along the bare arc $z(s)=\hat b_m({s})/{m^{3/2}}$ on the whole interval.

\paragraph{Leading exponential behavior}

We retain only the leading exponential contribution to the path integral in Eq.~\eqref{eq:first-path-integral}, namely $e^{-m^3{\cal S}[z^\ast_{x,x_f}]}$. The derivative with respect to $x$ then merely brings down a factor proportional to
\begin{equation}
\left.\partial_{x}{\cal S}[z^\ast_{x,x_f}]\right|_{x=0}=\left.\left(-1+2\sqrt{x}\right)\right|_{x=0}=-1,
\end{equation}
which is independent of $x_f$ for $x_f<1$. Hence, up to algebraic factors in $m$,
\begin{equation}
\Proba(\zeta>m)\ \propto\ \int_0^\infty dx_f\,x_f\,e^{-m^3{\cal S}[z^\ast_{0,x_f}]}.
\end{equation}
The action ${\cal S}[z^\ast_{0,x_f}]$, viewed as a function of $x_f$, has a unique minimum on $(0,1)$, the range of validity of Eq.~\eqref{eq:classical-action}, at
\begin{equation}
x_f^\ast=\frac14,\qquad\text{where}\qquad {\cal S}[z^\ast_{0,x_f^\ast}]=\frac1{12}.
\end{equation}
For $x_f\geq1$, the optimal path is the straight line $z(s)=x_f\,s$, which stays above the parabola, and its action $x_f^2/2\geq1/2$ exceeds $1/12$. At large $m$, the integral over $x_f$ is dominated by the vicinity of $x_f^\ast$. We conclude that
\begin{equation}
\ln\Proba(\zeta>m)\ \underset{m\to\infty}{\sim}\ -\frac{m^3}{12}.
\label{eq:large-m-semiclassical}
\end{equation}

The exponent $m^3/12$ follows directly from the classical action at the dominant saddle point $x=0$, $x_f=1/4$. The corresponding trajectory, shown in blue in Fig.~\ref{fig:conditioned-paths}, follows the parabola $s(1-s)$ from $s=0$ up to its vertex at $s=1/2$, and then stays at the constant height $1/4$. The whole action is accumulated along the arc, $\int_0^{1/2}ds\,(1-2s)^2/2=1/12$: the flat piece has zero velocity and costs nothing. The algebraic factors that the saddle-point integration over $x_f$ would generate are not reliable, since we have not integrated over the fluctuations of the path around the classical trajectory. These fluctuations do not merely contribute a power of $m$: as the exact solution will show, they also generate a term linear in $m$ in the exponent, see Eq.~\eqref{eq:large-m-exact}.

\subsection{Small-\texorpdfstring{$m$}{m} limit}

We now turn to the small-$m$ limit, in which a perturbative expansion turns out to be appropriate. The best starting point is Eq.~\eqref{eq:starting-expr-proba-small-m}, in which the small parameter is $\varepsilon=m^{3/2}$.
For $\varepsilon=0$, ${\cal K}_0$ is the propagator $K^{\text{BM}}_{\text{abs}}$ of the Brownian motion absorbed at $0$. The expansion of ${\cal K}_\varepsilon$ in powers of $\varepsilon$ is the standard Dyson expansion of a dressed propagator. At lowest non-trivial order,
\be
{\cal K}_\varepsilon(1;x,x_f)=K^{\text{BM}}_{\text{abs}}(1;x,x_f)
-2\varepsilon\int_0^1 ds\int_0^\infty d x'\,K^{\text{BM}}_{\text{abs}}(s;x, x')\, x'\,K^{\text{BM}}_{\text{abs}}(1-s; x',x_f)+O(\varepsilon^2).
\label{eq:Dyson}
\ee
From this expansion and that of the exponential, $e^{\varepsilon x_f}=1+\varepsilon x_f+\cdots$, we get
\begin{multline}
\Proba(\zeta>m)=\int_0^\infty dx_f\,x_f\,\left.\partial_{x}K^{\text{BM}}_{\text{abs}}(1;x,x_f)\right|_{x=0}
+\varepsilon \int_0^\infty dx_f\,x_f^2\,\left.\partial_{x}K^{\text{BM}}_{\text{abs}}(1;x,x_f)\right|_{x=0}\\
-2\varepsilon \int_0^\infty dx_f\,x_f \int_0^1 ds\int_0^\infty d x'\,\left.\partial_{x}K^{\text{BM}}_{\text{abs}}(s;x, x')\right|_{x=0}\, x'\,K^{\text{BM}}_{\text{abs}}(1-s; x',x_f)+O(\varepsilon^2).
\label{eq:expansion-beyond-Dyson}
\end{multline}
The prefactor $e^{-\varepsilon^2/6}$ in Eq.~\eqref{eq:starting-expr-proba-small-m} only contributes at order $\varepsilon^2$.
The different terms in this expression may be reduced using the following properties:
\begin{itemize}
\item[(i)] By the representation of the Bessel process~\eqref{eq:Bessel-0-from-abs-BM}, $x_f\left.\partial_{x}K^{\text{BM}}_{\text{abs}}(t;x,x_f)\right|_{x=0}=K^{\text{BES}_3}(t;0,x_f)$, which is a probability density in $x_f$, so that $\int_0^\infty dx_f\,K^{\text{BES}_3}(t;0,x_f)=1$.
\item[(ii)] $\int_0^\infty dy\,y\,K^{\text{BM}}_{\text{abs}}(t;x,y)=x$: this can be checked on the explicit expression of the propagator of the absorbed Brownian motion~\eqref{eq:propagator-BM-abs}.
\item[(iii)] $\E_0^{\text{BES}_3}(X_t)=2\sqrt{2t/\pi}$: this can also be checked explicitly using Eq.~\eqref{eq:Bessel-0-from-abs-BM}.
\end{itemize}

The lowest order in Eq.~\eqref{eq:expansion-beyond-Dyson}, namely
\begin{equation}
\int_0^\infty dx_f\,x_f\,\left.\partial_{x}K^{\text{BM}}_{\text{abs}}(1;x,x_f)\right|_{x=0},
\end{equation}
is easily reduced, as a direct consequence of (i):
\be
\Proba(\zeta>m)\big|_{\varepsilon^0}=\int_0^\infty dx_f\,K^{\text{BES}_3}(1;0,x_f)=1.
\label{eq:order-0}
\ee
This is expected: at this order, the parabola $\hat b_m$ reduces to the origin, which the Bessel process never reaches.

\begin{figure}[ht]
    \centering
    \includegraphics{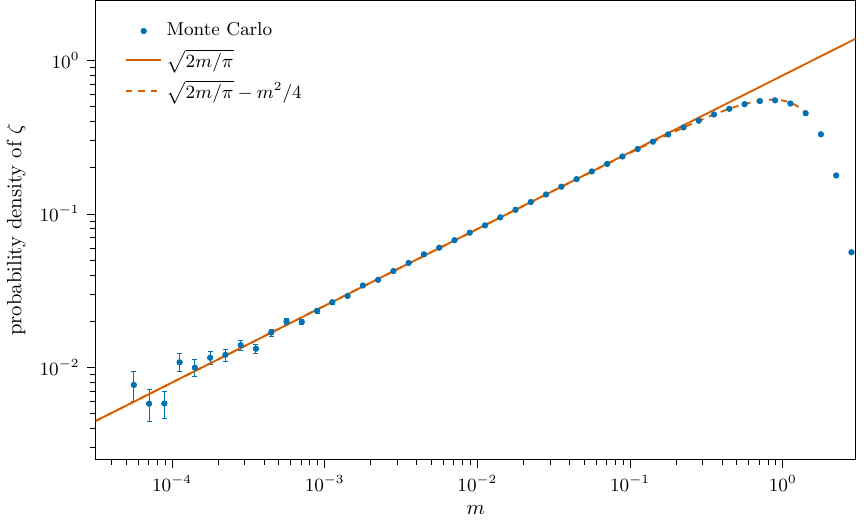}
    \caption{Probability density of $\zeta$ at small $m$, in logarithmic
    scales. Points: Monte Carlo estimate from $2\times10^8$ paths
    (Appendix~\ref{app:MC}), in logarithmic bins (ten per decade); error bars:
    one standard deviation. Full line: the leading small-$m$ behavior
    $\sqrt{2m/\pi}$. Dashed line: the same with the next correction,
    $\sqrt{2m/\pi}-m^2/4$.}
    \label{fig:small-m-numerics}
\end{figure}

As for the first of the terms that contribute at order $\varepsilon$, we may use (i) and (iii):
\begin{equation}
\varepsilon \int_0^\infty dx_f\,x_f^2\,\left.\partial_{x} K^{\text{BM}}_{\text{abs}}(1;x,x_f)\right|_{x=0}=\varepsilon\int_0^\infty dx_f\,x_f\,K^{\text{BES}_3}(1;0,x_f)=\varepsilon\,\E_0^{\text{BES}_3}(X_1)=2\sqrt{\frac{2}{\pi}}\,\varepsilon .
\end{equation}
As for the second of these terms, namely the first-order term of the Dyson expansion, one may use (ii) to integrate over $x_f$:
\begin{multline}
-2\varepsilon \int_0^\infty dx_f\,x_f\int_0^1 ds\int_0^\infty d x'\,\left.\partial_{x}K^{\text{BM}}_{\text{abs}}(s;x, x')\right|_{x=0}\, x'\,K^{\text{BM}}_{\text{abs}}(1-s; x',x_f)\\
=-2\varepsilon\int_0^1 ds\int_0^\infty d x'\,\left.\partial_{x}K^{\text{BM}}_{\text{abs}}(s;x, x')\right|_{x=0}\, x'^2.
\end{multline}
We then identify the three-dimensional Bessel propagator, and complete the calculation using (i) and (iii):
\begin{equation}
-2\varepsilon\int_0^1 ds\int_0^\infty d x'\, x'\,\left.\big[ x'\,\partial_{x}K^{\text{BM}}_{\text{abs}}(s;x, x')\big]\right|_{x=0}
=-2\varepsilon\int_0^1 ds\,\E_0^{\text{BES}_3}(X_s)=-\frac83\sqrt{\frac{2}{\pi}}\,\varepsilon .
\end{equation}
Putting these two contributions together, the term of order $\varepsilon$ reads
\be
\Proba(\zeta>m)\big|_{\varepsilon}=2\sqrt{\frac{2}{\pi}}\,\varepsilon-\frac83\sqrt{\frac{2}{\pi}}\,\varepsilon=-\frac23\sqrt{\frac{2}{\pi}}\,\varepsilon.
\label{eq:order-1}
\ee
Adding the contributions of orders $\varepsilon^0$ and $\varepsilon$, Eqs.~\eqref{eq:order-0} and~\eqref{eq:order-1} respectively, we obtain
\be
\Proba(\zeta>m)=1-\frac23\sqrt{\frac2\pi}\;m^{3/2}+O(m^3),
\qquad\text{i.e.}\qquad \frac{d}{dm}\Proba(\zeta\leq m)\underset{m\to0}{\simeq}\sqrt{\frac{2m}{\pi}}.
\ee
This formula is in excellent agreement with the Monte Carlo data; see Fig.~\ref{fig:small-m-numerics}.

Higher orders could be computed in the same way, by pushing the Dyson expansion~\eqref{eq:Dyson} further. We shall instead obtain the next order in Sec.~\ref{sec:exact}, by expanding the exact solution; see Eq.~\eqref{eq:small-m-second-order}.

\section{Exact solution}
\label{sec:exact}

We now turn to the exact solution. We start again from Eq.~\eqref{eq:starting-expr-proba-small-m}, which relates $\Proba(\zeta>m)$ to the propagator ${\cal K}_\varepsilon$ of a particle in the linear potential $V(\eta)=2\varepsilon\,\eta$, with $\varepsilon=m^{3/2}$, in the presence of an absorbing wall at the origin. By the Feynman-Kac formula~\cite{Feynman1948,Kac1949} (see also Sec.~4-1 of Ref.~\cite{FeynmanHibbs1965} and Sec.~III of Ref.~\cite{Majumdar2005}), this propagator solves, as a function of the time $t$ and of the final position $x_f$, the imaginary-time Schr\"odinger equation
\be
\partial_t\,{\cal K}_\varepsilon(t;x,x_f)=-H\,{\cal K}_\varepsilon(t;x,x_f),
\qquad
H\equiv-\frac12\frac{\partial^2}{\partial x_f^2}+2\varepsilon\,x_f,
\label{eq:Hamiltonian}
\ee
on the half-line $x_f>0$, with the initial condition ${\cal K}_\varepsilon(0;x,x_f)=\delta(x_f-x)$. The veto on the trajectories that go below $0$ in the path integral translates into the boundary condition ${\cal K}_\varepsilon(t;x,0)=0$. In the language of quantum mechanics, $H$, acting on functions on the half-line $x_f>0$ that vanish at the origin, is the Hamiltonian of a particle of unit mass (with $h=1$) subject to a constant force directed toward the origin; the Dirichlet condition acts as a hard wall that stops it there. The propagator ${\cal K}_\varepsilon$ is its Euclidean (namely imaginary-time) propagator, which reads, in Dirac's notation,
\be
{\cal K}_\varepsilon(t;x,x_f)=\langle x_f|\,e^{-tH}\,|x\rangle.
\label{eq:Dirac-propagator}
\ee
Here $|x\rangle$ denotes the state of the particle localized at $x>0$, normalized as $\langle x'|x\rangle=\delta(x'-x)$, and, for an operator $A$ acting on functions on the half-line that vanish at the origin, $\langle x_f|A|x\rangle$ denotes its integral kernel, defined by
\begin{equation}
(Af)(x_f)=\int_0^\infty dx\,\langle x_f|A|x\rangle\,f(x).
\end{equation}

The dependence on $m$ is conveniently absorbed into a rescaling of the positions. We define the rescaled initial and final positions
\be
v\equiv 2^{2/3}m^{1/2}\,x,\qquad u\equiv 2^{2/3}m^{1/2}\,x_f,
\ee
in terms of which
\be
H=2^{1/3}m\,L,\qquad L\equiv-\frac{\partial^2}{\partial u^2}+u.
\ee
The dimensionless Hamiltonian $L$ acts on functions of $u>0$ that vanish at $u=0$. Since $tH=\tau L$ with $\tau\equiv2^{1/3}m\,t$, the variable $\tau$ is the Euclidean time in the units of $L$, and $\langle u|\,e^{-\tau L}\,|v\rangle$ is the corresponding propagator, where $|u\rangle$ now denotes the state localized at the rescaled position $u$, normalized as $\langle u'|u\rangle=\delta(u'-u)$. The kernels of the same operator in the two variables differ by a Jacobian: by the definition of the integral kernel given after Eq.~\eqref{eq:Dirac-propagator}, $\langle x_f|A|x\rangle\,dx=\langle u|A|v\rangle\,dv$, and $dv=2^{2/3}m^{1/2}\,dx$. Applied to $A=e^{-H}=e^{-2^{1/3}m\,L}$, this gives ${\cal K}_\varepsilon(1;x,x_f)=2^{2/3}m^{1/2}\,\langle u|\,e^{-2^{1/3}m\,L}\,|v\rangle$: the whole dependence on $m$ is then carried by the Euclidean time $2^{1/3}m$, in addition to the explicit factors in Eq.~\eqref{eq:starting-expr-proba-small-m}. Changing the integration variable to $u$ in Eq.~\eqref{eq:starting-expr-proba-small-m}, and noticing that $\varepsilon\,x_f=2^{-2/3}m\,u$, all the factors $2^{2/3}m^{1/2}$ cancel, and we arrive at the compact form
\be
\Proba(\zeta>m)=e^{-m^3/6}\int_0^\infty du\,u\,e^{2^{-2/3}m\,u}\,\left.\partial_v\langle u|\,e^{-2^{1/3}m\,L}\,|v\rangle\right|_{v=0}.
\label{eq:proba-from-g}
\ee

\paragraph{Resolvent and integral representation}

We introduce the Laplace transform of the propagator with respect to the Euclidean time,
\be
\begin{aligned}
R_\sigma(v,u)&\equiv\int_0^\infty d\tau\,e^{-\sigma\tau}\,\langle u|\,e^{-\tau L}\,|v\rangle=\langle u|(\sigma+L)^{-1}|v\rangle,\\
\text{so that}\qquad\langle u|\,e^{-2^{1/3}m\,L}\,|v\rangle&=\int_{\gamma-i\infty}^{\gamma+i\infty}\frac{d\sigma}{2\pi i}\,e^{2^{1/3}m\,\sigma}\,R_\sigma(v,u),
\end{aligned}
\ee
where the real number $\gamma$ is chosen in such a way that the integration contour lies to the right of all singularities of the integrand. The function $R_\sigma$ is the Green's function of the Hamiltonian $L$ at energy $-\sigma$ (or resolvent). Since $(\sigma+L)(\sigma+L)^{-1}=1$, it obeys $[-\partial_u^2+u+\sigma]R_\sigma(v,u)=\delta(u-v)$. Moreover, $L$ being self-adjoint and real, the kernel of $(\sigma+L)^{-1}$ is symmetric, $R_\sigma(v,u)=R_\sigma(u,v)$, so that the same equation holds in the variable $v$:
\be
\left[-\frac{\partial^2}{\partial v^2}+v+\sigma\right]R_\sigma(v,u)=\delta(v-u),
\ee
with the boundary conditions $R_\sigma(0,u)=0$ and $R_\sigma(v,u)\to0$ as $v\to+\infty$. On each side of $v=u$, this is the Airy equation, in the variable $v+\sigma$. The standard construction of a one-dimensional Green's function, from the solution that satisfies the boundary condition at $0$ and the one that decays at infinity, gives
\be
R_\sigma(v,u)=\pi\,\frac{\mathrm{Ai}(v_>+\sigma)}{\mathrm{Ai}(\sigma)}\left[\mathrm{Ai}(\sigma)\,\mathrm{Bi}(v_<+\sigma)-\mathrm{Ai}(v_<+\sigma)\,\mathrm{Bi}(\sigma)\right],
\ee
where $v_<\equiv\min(v,u)$ and $v_>\equiv\max(v,u)$. The overall factor $\pi$ stems from the Wronskian of the Airy functions, $\mathrm{Ai}\,\mathrm{Bi}'-\mathrm{Ai}'\,\mathrm{Bi}=1/\pi$. Thanks to the same identity, the derivative at the wall, which is all we need in Eq.~\eqref{eq:proba-from-g}, takes a remarkably simple form:
\be
\left.\partial_v R_\sigma(v,u)\right|_{v=0}=\frac{\mathrm{Ai}(u+\sigma)}{\mathrm{Ai}(\sigma)}.
\ee
As always for a Green's function, the singularities in $\sigma$ sit at the bound-state energies, here at $\sigma=-E$ with $E$ in the spectrum of $L$: they are the zeros of the Airy function, all located on the negative real axis. Inserting these formulas into Eq.~\eqref{eq:proba-from-g}, we get the integral representation
\be
\Proba(\zeta>m)=e^{-m^3/6}\int_{\gamma-i\infty}^{\gamma+i\infty}\frac{d\sigma}{2\pi i}\,e^{2^{1/3}m\,\sigma}\,\Phi(\sigma,m),
\qquad
\Phi(\sigma,m)\equiv\int_0^\infty du\,u\,e^{2^{-2/3}m\,u}\,\frac{\mathrm{Ai}(u+\sigma)}{\mathrm{Ai}(\sigma)},
\label{eq:exact-contour}
\ee
which is exact for all $m>0$, the integral over $u$ in $\Phi$ being performed before the integral over $\sigma$. At large $|\sigma|$, the asymptotic behavior of the Airy function gives $\mathrm{Ai}(u+\sigma)/\mathrm{Ai}(\sigma)\simeq e^{-\sqrt{\sigma}\,u}$, hence $\Phi(\sigma,m)\simeq\int_0^\infty du\,u\,e^{-\sqrt{\sigma}\,u}=1/\sigma$: the integral over $\sigma$ converges only conditionally, thanks to the oscillations of $e^{2^{1/3}m\,\sigma}$ along the contour.

\paragraph{Series representation}

The integrand in Eq.~\eqref{eq:exact-contour} has simple poles at the zeros $z_n<0$ ($n=1,2,\dots$) of the Airy function, with residues proportional to $1/\mathrm{Ai}'(z_n)$. Closing the contour in the half-plane $\Re\sigma<0$ and collecting the residues, we get
\be
\Proba(\zeta>m)=e^{-m^3/6}\sum_{n\geq1}\frac{e^{2^{1/3}m\,z_n}}{\mathrm{Ai}'(z_n)}\int_0^\infty du\,u\,e^{2^{-2/3}m\,u}\,\mathrm{Ai}(u+z_n).
\label{eq:exact}
\ee

We shall not attempt to justify this step by bounding the integrand on large arcs, which is delicate since the poles accumulate along the negative real axis. Instead, we observe that the series~\eqref{eq:exact} can be established independently: it is nothing but the spectral decomposition of the Euclidean propagator on the eigenstates of $L$. Indeed, on the half-line with the Dirichlet boundary condition at the origin, the operator $L$ is self-adjoint and has a purely discrete spectrum, since its potential is confining. Its energy levels are $-z_n$, and the normalized wave functions of the corresponding eigenstates read
\be
\psi_n(u)=\frac{\mathrm{Ai}(u+z_n)}{|\mathrm{Ai}'(z_n)|},
\ee
as follows from $\int_{z_n}^\infty dy\,\mathrm{Ai}^2(y)=[\mathrm{Ai}'(z_n)]^2$. Hence
\be
\langle u|\,e^{-2^{1/3}m\,L}\,|v\rangle=\sum_{n\geq1}e^{2^{1/3}m\,z_n}\,\psi_n(v)\,\psi_n(u).
\ee
Only the derivative of this expression at $v=0$ enters Eq.~\eqref{eq:proba-from-g}. Since $\psi_n'(0)=\mathrm{Ai}'(z_n)/|\mathrm{Ai}'(z_n)|$, it reads
\be
\left.\partial_v\langle u|\,e^{-2^{1/3}m\,L}\,|v\rangle\right|_{v=0}=\sum_{n\geq1}e^{2^{1/3}m\,z_n}\,\frac{\mathrm{Ai}(u+z_n)}{\mathrm{Ai}'(z_n)},
\ee
and inserting it into Eq.~\eqref{eq:proba-from-g} gives back Eq.~\eqref{eq:exact}. Each term is the contribution of one energy level $E_n=2^{1/3}|z_n|\,m$ of $H$, weighted by $e^{-E_n}$.

The exchange of the sum over $n$ and of the integral over $u$ is legitimate. Indeed, the Airy function is bounded on the real axis, and decays faster than any exponential for positive arguments. Splitting the integral over $u$ at $u=|z_n|$, one sees that it is bounded in absolute value by $e^{2^{-2/3}m|z_n|}$ times a polynomial in $|z_n|$. Hence the $n$-th term of the series is bounded by a polynomial in $|z_n|$ times $e^{-2^{-2/3}m|z_n|}$. Since $|z_n|\simeq(3\pi n/2)^{2/3}$ at large $n$, the series converges absolutely for all $m>0$.

The same estimate shows that the number of terms that need to be kept grows like $m^{-3/2}$ when $m$ becomes small. The series~\eqref{eq:exact} is thus well suited to large and moderate values of $m$, while the integral representation~\eqref{eq:exact-contour} is the appropriate tool at small $m$, as we shall see below.

\begin{figure}[tbp]
    \centering
    \includegraphics{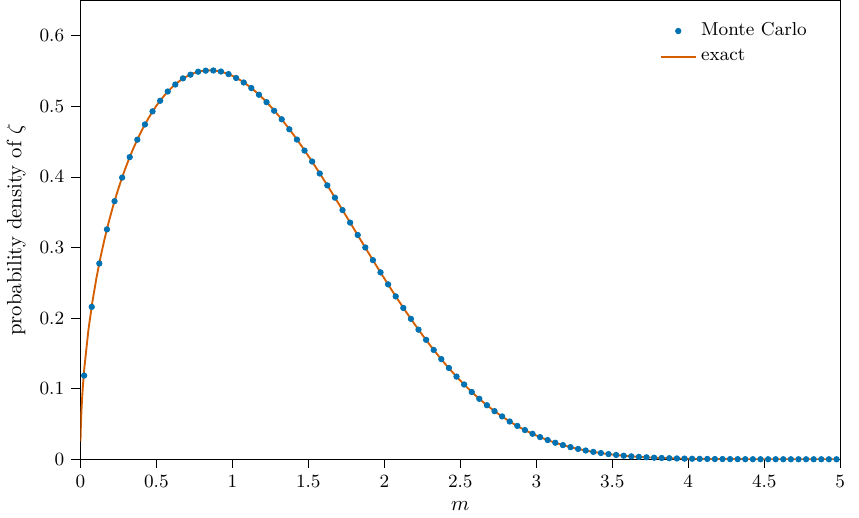}
    \caption{Probability density of $\zeta$. Points: Monte Carlo estimate
    from $2\times10^8$ paths, in bins of width $0.05$; error bars are smaller
    than the symbols. Full line: exact density obtained from the
    series~\eqref{eq:exact} (Appendix~\ref{app:numerics}).}
    \label{fig:exact-vs-MC}
\end{figure}

The probability density of $\zeta$ that follows from Eq.~\eqref{eq:exact} can be cross-checked with the Monte Carlo data: perfect agreement is obtained, see Fig.~\ref{fig:exact-vs-MC}.

\paragraph{Large-\texorpdfstring{$m$}{m} asymptotics}

At large $m$, namely at long Euclidean times, the sum over $n$ in Eq.~\eqref{eq:exact} is dominated by the ground state $n=1$. The integral over $u$ can actually be evaluated in closed form for every $n$, up to a remainder which is negligible at large $m$. We extend the integration down to $u=-\infty$, and use the well-known integral
\be
\int_{-\infty}^{+\infty}dy\,e^{qy}\,\mathrm{Ai}(y)=e^{q^3/3}\qquad(q>0),
\ee
together with its derivative with respect to $q$. This gives
\be
\int_0^\infty du\,u\,e^{2^{-2/3}m\,u}\,\mathrm{Ai}(u+z_n)=\left(2^{-4/3}m^2+|z_n|\right)e^{m^3/12+2^{-2/3}|z_n|\,m}-\rho_n(m),
\label{eq:u-integral-exact}
\ee
where the remainder
\be
\rho_n(m)\equiv\int_{-\infty}^0du\,u\,e^{2^{-2/3}m\,u}\,\mathrm{Ai}(u+z_n)
\ee
is the contribution of the added range $u<0$. Since $|\mathrm{Ai}|\leq0.536$ on the real axis, this remainder is bounded: $|\rho_n(m)|\leq2^{4/3}\times0.536/m^2\leq1.36/m^2$. Inserting Eq.~\eqref{eq:u-integral-exact} into Eq.~\eqref{eq:exact}, we arrive at the exact rewriting
\be
\Proba(\zeta>m)=\sum_{n\geq1}\frac{2^{-4/3}m^2+|z_n|}{\mathrm{Ai}'(z_n)}\exp\!\left(-\frac{m^3}{12}-2^{-2/3}|z_n|\,m\right)
-e^{-m^3/6}\sum_{n\geq1}\frac{e^{-2^{1/3}|z_n|\,m}}{\mathrm{Ai}'(z_n)}\,\rho_n(m).
\label{eq:exact-rewritten}
\ee
At large $m$, the second sum is smaller than the first one by a factor smaller than $e^{-m^3/12}$. In the first sum, the $n$-th term is suppressed with respect to the first one by a factor $e^{-2^{-2/3}(|z_n|-|z_1|)\,m}=e^{-(E_n-E_1)/2}$, up to algebraic factors: the integral over $u$ grows with $n$ as $e^{E_n/2}$, which halves the exponent that the factor $e^{-E_n}$ alone would give. We thus obtain
\begin{equation}
\Proba(\zeta>m)=\frac{2^{-4/3}m^2+|z_1|}{\mathrm{Ai}'(z_1)}\,\exp\!\left(-\frac{m^3}{12}-2^{-2/3}|z_1|\,m\right)\left[1+O\!\left(e^{-2^{-2/3}(|z_2|-|z_1|)\,m}\right)\right],
\label{eq:large-m-exact}
\end{equation}
where $z_1\approx-2.33811$, $z_2\approx-4.08795$ and $\mathrm{Ai}'(z_1)\approx0.70121$, that is
\begin{equation}
\Proba(\zeta>m)\simeq0.5659\left(m^2+5.892\right)\exp\!\left(-\frac{m^3}{12}-1.4729\,m\right),
\end{equation}
up to corrections of relative order $e^{-1.102\,m}$. The leading large-$m$ behavior is thus $0.5659\,m^2\,{\exp}(-m^3/12-1.4729\,m)$, and its only algebraic correction is the term $2^{4/3}|z_1|/m^2\approx5.892/m^2$ in the prefactor. This correction decays slowly: it still amounts to $65\%$ at $m=3$.

\begin{figure}[tbp]
    \centering
    \includegraphics{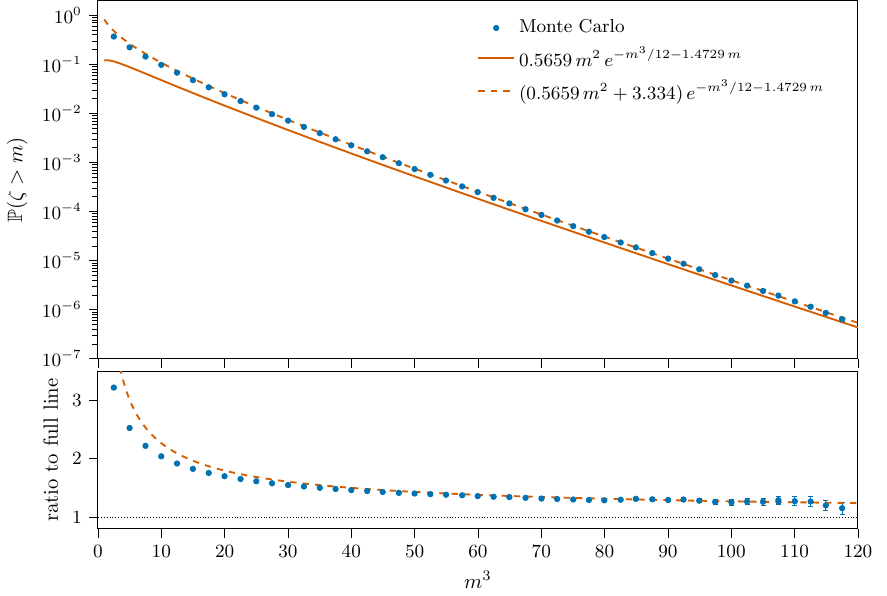}
    \caption{Top: survival function $\Proba(\zeta>m)$ against $m^3$, in
    logarithmic scale. Points: Monte Carlo estimate from $2\times10^8$ paths,
    shown up to the value of $m$ where 100 paths survive. Full line: the
    leading large-$m$ behavior, $0.5659\,m^2\exp(-m^3/12-1.4729\,m)$. Dashed
    line: the asymptotic formula~\eqref{eq:large-m-exact}, namely the contribution
    of the ground state ($n=1$ in Eq.~\eqref{eq:exact}) with its full prefactor,
    $[2^{-4/3}m^2+|z_1|]\exp(-m^3/12-2^{-2/3}|z_1|\,m)/\mathrm{Ai}'(z_1)$, which
    differs from the former by the factor $1+2^{4/3}|z_1|/m^2$. Bottom: ratio of
    the Monte Carlo data and of the dashed line to the full line. The
    approach to the leading behavior is controlled by the $1/m^2$
    correction, and is therefore slow.}
    \label{fig:large-m}
\end{figure}

The integral over $u$ in Eq.~\eqref{eq:u-integral-exact} is dominated by large values of $u$, of order $m^2$, at which $\mathrm{Ai}(u+z_n)$ decays like $e^{-\frac23u^{3/2}}$. The exponent $2^{-2/3}m\,u-\frac23u^{3/2}$ is maximum at $u^\ast=2^{-4/3}m^2$, where it takes the value $m^3/12$. This corresponds to $x_f^\ast=2^{-2/3}m^{-1/2}u^\ast=m^{3/2}/4$, namely to $1/4$ in the units of the large-$m$ analysis of Sec.~\ref{sec:asymptotics}, in which $h=1/m^3$ and the positions are thus rescaled by $\sqrt{h}=m^{-3/2}$: we recover the classical saddle point.
The comparison with the Monte Carlo data is shown in Fig.~\ref{fig:large-m}.

The term linear in $m$ has a simple interpretation, which the exact solution confirms. In the frame of the parabola (Sec.~\ref{sec:barrier}), in which positions are measured from the parabola, the parabola becomes the wall at the origin, and the distance of the path to it evolves with the Hamiltonian $H$. As long as the classical trajectory follows the parabola, the path is held against this wall by the linear potential (within a distance of order $m^{-1/2}$ of it, much smaller than the height $m^{3/2}/4$ of the parabola); since the energy levels of $H$ are separated by gaps of order $m$, only the ground state contributes, so that a time $s_2$ spent along the parabola multiplies the classical weight by a factor $e^{-E_1s_2}$. For a final position $x_f=m^{3/2}\xi$, with $0<\xi<1$, the classical trajectory follows the parabola up to the time $s_2=1-\sqrt{\xi}$, and then moves away from it (see Sec.~\ref{sec:large-m}). This is exactly what the ground-state term of Eq.~\eqref{eq:exact} gives. At $u=2^{2/3}m^2\xi$, its integrand contains $e^{-m^3/6}\,e^{2^{-2/3}m\,u}\,e^{-E_1}\,\mathrm{Ai}(u+z_1)$, and $\mathrm{Ai}(u+z_1)\simeq\mathrm{Ai}(u)\,e^{|z_1|\sqrt{u}}$ at large $u$. Up to algebraic factors, $e^{-m^3/6}\,e^{2^{-2/3}m\,u}\,\mathrm{Ai}(u)$ is the classical weight $e^{-m^3{\cal S}[z^\ast_{0,\xi}]}$ of Eq.~\eqref{eq:classical-action}, while $|z_1|\sqrt{u}=E_1\sqrt{\xi}$, so that the remaining factor is $e^{-E_1}e^{|z_1|\sqrt{u}}=e^{-E_1(1-\sqrt{\xi})}=e^{-E_1s_2}$: the tail of the ground-state wave function compensates the factor $e^{-E_1}$ over the time $1-s_2=\sqrt{\xi}$ during which the trajectory is away from the wall. The dominant final position $\xi=1/4$ corresponds to $s_2=1/2$, hence the term $E_1/2=2^{-2/3}|z_1|\,m$ in Eq.~\eqref{eq:large-m-exact}. The same ground state governs the fluctuations of a Brownian motion conditioned to stay above a parabola~\cite{FerrariSpohn2005} (see also Ref.~\cite{ISV2015}).

\paragraph{Small-\texorpdfstring{$m$}{m} expansion}

The integral representation~\eqref{eq:exact-contour} provides a check of the small-$m$ expansion obtained perturbatively in Sec.~\ref{sec:asymptotics}. It also makes the structure of the expansion transparent, and gives access to higher orders at a moderate cost.

When $m$, and thus the Euclidean time $2^{1/3}m$, is small, the integral over $\sigma$ is controlled by the behavior of $\Phi$ at large $|\sigma|$, namely by the high-energy behavior of the Green's function. The integral over $u$ that defines $\Phi$ is then dominated by the region $u\sim|\sigma|^{-1/2}$, in which both arguments of the ratio $\mathrm{Ai}(u+\sigma)/\mathrm{Ai}(\sigma)$ are large. We may thus replace the two Airy functions by their asymptotic expansion
\begin{equation}
\mathrm{Ai}(z)=\frac{e^{-\frac23z^{3/2}}}{2\sqrt{\pi}\,z^{1/4}}\left[1-\frac{5}{48\,z^{3/2}}+\frac{385}{4608\,z^{3}}+\cdots\right],
\end{equation}
valid at large $|z|$ for $|\arg z|<\pi$, and expand the ratio in powers of $\sigma^{-3/2}$ at fixed $\sqrt{\sigma}\,u$. At leading order, the exponential factors give $e^{-\sqrt{\sigma}\,u}$, since $\frac23\big[(u+\sigma)^{3/2}-\sigma^{3/2}\big]=\sqrt{\sigma}\,u+u^2/(4\sqrt{\sigma})+\cdots$. Taking into account the subsequent terms of this expansion of the exponent, as well as the prefactors $z^{-1/4}$ and the brackets of the two Airy functions, we get
\be
\frac{\mathrm{Ai}(u+\sigma)}{\mathrm{Ai}(\sigma)}=e^{-\sqrt{\sigma}\,u}\left[1-\left(\frac{u^2}{4\sigma^{1/2}}+\frac{u}{4\sigma}\right)+\left(\frac{u^4}{32\,\sigma}+\frac{5u^3}{48\,\sigma^{3/2}}+\frac{5u^2}{32\,\sigma^2}+\frac{5u}{32\,\sigma^{5/2}}\right)+\cdots\right].
\label{eq:Airy-ratio}
\ee
The $k$-th group of terms collects the terms of order $\sigma^{-3k/2}$ at fixed $\sqrt{\sigma}\,u$. Expanding also the factor $e^{2^{-2/3}m\,u}$ of $\Phi$ in Eq.~\eqref{eq:exact-contour} in powers of $m$, we perform the integration over $u$ term by term with $\int_0^\infty du\,u^\ell\,e^{-\sqrt{\sigma}\,u}=\ell!/\sigma^{(\ell+1)/2}$, which results in an asymptotic double series:
\be
\Phi(\sigma,m)=\frac{1}{\sigma}\sum_{j,k\geq0}c_{jk}\left(\frac{2^{-2/3}m}{\sigma^{1/2}}\right)^{j}\left(\frac{1}{\sigma^{3/2}}\right)^{k},
\label{eq:Phi-large-sigma}
\ee
where the index $j$ counts the powers of $m$ generated by the expansion of the factor $e^{2^{-2/3}m\,u}$, and $k$ labels the groups of terms in Eq.~\eqref{eq:Airy-ratio}. For $k=0$, the above integral with $\ell=j+1$ gives $c_{j0}=j+1$. The other coefficients that we shall need are
\be
c_{01}=-2,\qquad c_{11}=-\frac{15}{2},\qquad c_{02}=\frac{15}{2}.
\ee
For instance, the first correction in Eq.~\eqref{eq:Airy-ratio}, $-\big(u^2/(4\sigma^{1/2})+u/(4\sigma)\big)$, multiplied by the factor $u$ of $\Phi$ and integrated, gives $-\big(3!/4+2!/4\big)\,\sigma^{-5/2}$, namely $c_{01}=-2$.
The integration over $\sigma$ is then performed term by term (we do not attempt to justify this step, which generates an asymptotic expansion at small $m$), with the help of the identity
\be
\int_{\gamma-i\infty}^{\gamma+i\infty}\frac{d\sigma}{2\pi i}\,e^{2^{1/3}m\,\sigma}\,\sigma^{-\nu}=\frac{(2^{1/3}m)^{\nu-1}}{\Gamma(\nu)}
\qquad(m>0,\ \nu>0,\ \gamma>0).
\ee
The term labeled by $(j,k)$ in Eq.~\eqref{eq:Phi-large-sigma} is seen to contribute
\be
c_{jk}\,\frac{2^{(k-j)/2}}{\Gamma\!\left(1+\frac{j+3k}{2}\right)}\,m^{3(j+k)/2}.
\ee
The small-$m$ expansion is thus an expansion in powers of $m^{3/2}$, and the order $p$ collects the finite set of terms such that $j+k=p$.

At order $p=1$, the terms $(1,0)$ and $(0,1)$ contribute $2\sqrt{2/\pi}\,m^{3/2}$ and $-\frac83\sqrt{2/\pi}\,m^{3/2}$ respectively. We recover the result of Sec.~\ref{sec:asymptotics}, and the correspondence holds term by term: the former, which stems from the factor $e^{2^{-2/3}m\,u}$, reproduces the first term in Eq.~\eqref{eq:order-1}, while the latter, which stems from the linear potential, reproduces the second one, namely the first-order term of the Dyson expansion.

At order $p=2$, the terms $(2,0)$, $(1,1)$ and $(0,2)$ contribute $\left(\frac32-\frac{15}{4}+\frac52\right)m^3=m^3/4$. Taking into account the prefactor $e^{-m^3/6}$, we arrive at
\be
\Proba(\zeta>m)=1-\frac23\sqrt{\frac{2}{\pi}}\,m^{3/2}+\frac{m^3}{12}+O(m^{9/2}),
\qquad\text{i.e.}\qquad
\frac{d}{dm}\Proba(\zeta\leq m)=\sqrt{\frac{2m}{\pi}}-\frac{m^2}{4}+O(m^{7/2}).
\label{eq:small-m-second-order}
\ee
We have checked this expansion against the Monte Carlo data; see Fig.~\ref{fig:small-m-numerics}.

\section{Conclusion}
\label{sec:conclusion}

We have determined the distribution of the random variable $\zeta$ defined in Eq.~\eqref{eq:zeta-HLW}, which governs, at order $\Delta^{2/3}$, the logarithm of the number of particles at a distance $\Delta$ behind the leader of a cluster of the branching Brownian motion. Using the scaling and time-inversion invariances of the three-dimensional Bessel process, we have mapped $\Proba(\zeta>m)$ onto the Euclidean propagator of a particle in a linear potential bounded by a hard wall, and obtained it exactly, both as a contour integral, Eq.~\eqref{eq:exact-contour}, and as a series over the zeros of the Airy function, Eq.~\eqref{eq:exact}. At small $m$, the density of $\zeta$ behaves as $\sqrt{2m/\pi}-m^2/4$, Eq.~\eqref{eq:small-m-second-order}. At large $m$, $\Proba(\zeta>m)$ decays as $\exp(-m^3/12-2^{-2/3}|z_1|\,m)$, with the prefactor given in Eq.~\eqref{eq:large-m-exact}: the exponent $m^3/12$ is the action of the classical trajectory that follows the parabola up to its vertex, and the term linear in $m$ is the ground-state energy of this particle, multiplied by the time, $1/2$, during which the trajectory follows the parabola. These results agree with Monte Carlo simulations of the Bessel process in which the discretization error is rigorously bracketed (Appendix~\ref{app:MC}), and so does the full density of $\zeta$ obtained from the series~\eqref{eq:exact}, over the whole range of $m$ (Fig.~\ref{fig:exact-vs-MC}).

Our results concern the limiting distribution of the coefficient of $\Delta^{2/3}$. At the values of $\Delta$ that are accessible numerically, such as $20\leq\Delta\leq100$ in Ref.~\cite{Hofer2023}, $\Delta^{2/3}$ is only between $7$ and $22$, and the corrections to Eq.~\eqref{eq:sp} cannot be neglected. A natural next step is to go back to the random variable $N(\Delta)$ of Eq.~\eqref{eq:def-N}, before its saddle-point evaluation. Its distribution at finite $\Delta$ includes the random prefactor of order unity discussed in Appendix~\ref{app:prefactor}, and the effect of the finite width of the region that dominates the integral over $t$. A quantitative comparison with the branching Brownian motion at finite $\Delta$ would, in addition, require the term of order $\Delta^{1/3}$ in the exponent and the discreteness of the branching events, which $N(\Delta)$ leaves out.

\section*{Acknowledgments}

We thank Krzysztof Golec-Biernat, Piotr Korcyl and Tomasz Stebel for collaboration in the initial stages of this work.
S.M. thanks the Institute of Theoretical Physics of the Jagiellonian University for its hospitality, and acknowledges the support of the Visiting Professors Program of the Jagiellonian University.
F.C. acknowledges support from the Polish National Science Center (NCN) grants No.~2022/46/E/ST2/00346 and No.~2025/59/B/ST2/02292.

\textbf{Use of AI tools.} Parts of this work were carried out with the assistance of the AI model Claude (Anthropic; Claude Fable~5.2 and Claude Opus~5.5). It was used to draft parts of the text and of the derivations, to check analytical and numerical calculations, to write the Monte Carlo code used for Figs.~\ref{fig:conditioned-paths}--\ref{fig:large-m} and Appendix~\ref{app:MC}, and to check bibliographic references. ChatGPT~6 (OpenAI, free version) was also used for parts of the derivations in Sec.~\ref{sec:exact} and for checks. The authors have checked all results and revised the text, and take full responsibility for the content of this paper.

\appendix

\section{The random variable \texorpdfstring{$N(\Delta)$}{N(Δ)}}
\label{app:prefactor}

\subsection{Derivation of \texorpdfstring{Eq.~\eqref{eq:def-N}}{Eq. (1.2)} from the spine picture}
\label{app:derivation-N}

Reference~\cite{LMM2022} considers a BBM whose rightmost particle at a large final time $T$ is conditioned to be at a position $x_T$ far ahead of its mean position. Let $R_t$ be the position, at time $t\le T$, of the ancestor of this particle (the spine), and $\tilde t\equiv T-t$ the time that separates $t$ from the final time. In a mean-field approximation, in which the branchings off the spine form a Poisson point process in time of intensity~$2$ and each subtree contributes its typical density, the density of particles at the position $x_T-\Delta$ reads [Eq.~(20) of Ref.~\cite{LMM2022}]
\be
N\simeq2\int_0^T d\tilde t\;n_{\text{typical}}\big(\tilde t,x_T-\Delta-R_{T-\tilde t}\big),
\label{eq:LMM-20}
\ee
where the typical density of particles that a BBM started at $x$ places at $y$ after the time $\tilde t$ is [Eq.~(22) of Ref.~\cite{LMM2022}]
\be
n_{\text{typical}}(\tilde t,y-x)\simeq c'\,(x+m_{\tilde t}-y)\,e^{-\sqrt{2}\,(y-x-m_{\tilde t})}\exp\left[-\frac{(y-x-m_{\tilde t})^2}{2\tilde t}\right]\ind{x+m_{\tilde t}-y\geq0},
\label{eq:LMM-22}
\ee
$c'$ being a constant and $m_{\tilde t}=\sqrt{2}\,\tilde t-\frac{3}{2\sqrt2}\ln\tilde t+O(1)$ the mean position of the rightmost particle of a BBM at time $\tilde t$. The spine enters through
\be
B_{\tilde t}\equiv x_T-\sqrt{2}\,\tilde t-R_{T-\tilde t},
\ee
which is a three-dimensional Bessel bridge [Eqs.~(14)--(17) of Ref.~\cite{LMM2022}], and thus, at fixed $\tilde t$ and as $T\to\infty$, a three-dimensional Bessel process starting at $0$ (consistently, $B_{\tilde t}/\sqrt{\tilde t}$ has the distribution of $B_1$ [Eq.~(19) of Ref.~\cite{LMM2022}]). Setting $x=R_{T-\tilde t}$ and $y=x_T-\Delta$, we get $y-x-m_{\tilde t}=B_{\tilde t}-\Delta+\frac{3}{2\sqrt2}\ln\tilde t+O(1)$. Keeping the logarithm only in the first exponential of Eq.~\eqref{eq:LMM-22}, where it generates a power of $\tilde t$, and letting $T\to\infty$, Eq.~\eqref{eq:LMM-20} becomes, up to a constant factor [Eq.~(24) of Ref.~\cite{LMM2022}],
\be
N\propto\int_0^\infty\frac{d\tilde t}{\tilde t^{3/2}}\,\big(\Delta-B_{\tilde t}\big)\exp\left[\sqrt2\,\big(\Delta-B_{\tilde t}\big)-\frac{\big(\Delta-B_{\tilde t}\big)^2}{2\tilde t}\right]\ind{B_{\tilde t}\leq\Delta}.
\label{eq:LMM-24}
\ee
At large $\Delta$, this integral is dominated by $\tilde t\sim\Delta^{4/3}$, where $B_{\tilde t}\sim\Delta^{2/3}$ (see Sec.~\ref{sec:intro}). There, the exponent reads
\begin{equation}
\sqrt2\,\Delta-\sqrt2\,B_{\tilde t}-\frac{\Delta^2}{2\tilde t}+\frac{\Delta\,B_{\tilde t}}{\tilde t}-\frac{B_{\tilde t}^2}{2\tilde t},
\end{equation}
in which the first term is of order $\Delta$, the next two are of order $\Delta^{2/3}$, and the last two of order $\Delta^{1/3}$ and $1$, respectively. Keeping only the terms of order $\Delta$ and $\Delta^{2/3}$, dropping the algebraic prefactor $(\Delta-B_{\tilde t})/\tilde t^{3/2}$, as well as the indicator, which is equal to $1$ in the dominant region, and renaming $\tilde t$ as $t$, we arrive at Eq.~\eqref{eq:def-N}.

This derivation is consistent with the rigorous analysis of Ref.~\cite{HLW2026}, in which the corresponding result is established for the cluster of the BBM itself (see Eq.~(1.46) and Prop.~4.3 therein).

\subsection{Saddle point and prefactor}
\label{app:saddle-prefactor}

Equation~\eqref{eq:def-N-1} may suggest that the exponential in Eq.~\eqref{eq:sp} comes with a prefactor of order $\Delta^{4/3}$. This is not the case. Near the time $s^\ast$ at which $\sqrt{2}\,B_s+1/(2s)$ reaches its
minimum $\zeta$, the path behaves on both sides like $\sqrt{2}$ times a Bessel process started at~$0$,
and thus rises as the square root of $|s-s^\ast|$; the integral in
Eq.~\eqref{eq:def-N-1} therefore collects a window of width of order
$\Delta^{-4/3}$, which compensates the factor $\Delta^{4/3}$. We expect
\be
N(\Delta)\simeq\frac{J}{2}\,\exp\left(\sqrt{2}\Delta-\Delta^{2/3}\zeta\right),
\qquad
J\equiv\int_{-\infty}^{+\infty}du\,e^{-Q_u},
\label{eq:sp-prefactor}
\ee
where $(Q_u)_{u\geq0}$ and $(Q_{-u})_{u\geq0}$ are two independent
three-dimensional Bessel processes starting at $0$, independent of $\zeta$ in the
large-$\Delta$ limit. The factor $1/2$ stems from the scaling property of the Bessel process (Sec.~\ref{sec:formulation}): $(\sqrt{2}\,Q_{u/2})_{u\geq0}$ has the same law as $(Q_u)_{u\geq0}$. The mean of $J$ follows from the Green function of the
Bessel process, $\int_0^\infty du\,K^{\text{BES}_3}(u;0,x)=2x$, which gives
$\E(J)=4$. The random factor $J$ only affects $\ln N(\Delta)$ at order~$1$.

\section{Monte Carlo simulations}
\label{app:MC}

By Eq.~\eqref{eq:survival}, $\zeta$ has the same distribution as
\be
\left[\inf_{0<t<1}\frac{X_t}{p(t)}\right]^{2/3},\qquad p(t)\equiv t(1-t),
\label{eq:MC-zeta}
\ee
where $X$ is a three-dimensional Bessel process starting at $0$. (The identity holds in distribution only, since the process $X$ of Eq.~\eqref{eq:survival} is obtained from the process $B$ of Eq.~\eqref{eq:zeta-HLW} by an $m$-dependent change of time.) Each simulated path of $X$ thus provides a sample of $\zeta$, and the paths together estimate $\Proba(\zeta>m)$ for all $m$ at once.

We sample $X$ exactly, as the norm of a three-dimensional Brownian motion, at the times of a grid $0=t_0<t_1<\dots<t_{2n}=1$. Between two consecutive grid times, the infimum of $X/p$ cannot be sampled exactly, because $p$ is not linear, but the infimum of $X$ divided by a linear function can. We therefore bound $p$ from below and from above by linear functions on each interval, and obtain, for each path, two numbers $\zeta_-\leq\zeta_+$ such that $\Proba(\zeta_->m)\leq\Proba(\zeta>m)\leq\Proba(\zeta_+>m)$ for all $m$.

On an interval $[t_i,t_{i+1}]$ of length $\delta_i$, given its end values $x_i\equiv X_{t_i}$ and $x_{i+1}\equiv X_{t_{i+1}}$, the path of $X$ is a Brownian bridge conditioned to stay positive, independent of the path outside the interval. Let $\ell\geq0$ be a linear function on the interval, with end values $\ell_0$ and $\ell_1$. Since $X_t>y\,\ell(t)$ implies $X_t>0$, the method of images gives, for $0\leq y\leq\min(x_i/\ell_0,x_{i+1}/\ell_1)$,
\be
\Proba\Big[\inf_{t_i\leq t\leq t_{i+1}}\frac{X_t}{\ell(t)}>y\,\Big|\,x_i,x_{i+1}\Big]
=\frac{1-e^{-2(x_i-y\ell_0)(x_{i+1}-y\ell_1)/\delta_i}}{1-e^{-2x_ix_{i+1}/\delta_i}}.
\label{eq:MC-line}
\ee
Setting the right-hand side equal to $1-w$, with $w$ uniform on $(0,1]$, and solving for $y$, the infimum is sampled as
\be
y=\frac{\delta_i\,\theta}{(x_i\ell_1+x_{i+1}\ell_0)+\sqrt{(x_i\ell_1-x_{i+1}\ell_0)^2+2\delta_i\ell_0\ell_1\,(2x_ix_{i+1}/\delta_i-\theta)}},
\qquad
\theta\equiv\ln\!\big[1+w\big(e^{2x_ix_{i+1}/\delta_i}-1\big)\big],
\label{eq:MC-inverse}
\ee
a form that is numerically stable: since $0\leq\theta\leq2x_ix_{i+1}/\delta_i$, it involves no difference of nearly equal quantities, provided that $\theta$ and $2x_ix_{i+1}/\delta_i-\theta=-\ln\!\big[w+(1-w)\,e^{-2x_ix_{i+1}/\delta_i}\big]$ are evaluated in forms that avoid the overflow of $e^{2x_ix_{i+1}/\delta_i}$.

On the same interval, the parabola $p$ lies between its chord $C_i$ and $C_i+\delta_i^2/4$, since $p(t)-C_i(t)=(t-t_i)(t_{i+1}-t)$. Hence the infimum of $X/p$ lies between those of $X/(C_i+\delta_i^2/4)$ and of $X/C_i$. We sample the latter two from Eq.~\eqref{eq:MC-inverse} with the same $w$, which yields two numbers $y_i^-\leq y_i^+$ whose distributions bracket that of the infimum of $X/p$ on the interval.

On the first interval, $X$ starts at $0$ and Eq.~\eqref{eq:MC-line} does not apply. There, $t(1-t_1)\leq p(t)\leq t$, and the infimum of $X_t/t$ over $(0,t_1]$ can be sampled exactly: by time inversion (see Sec.~\ref{sec:formulation}), $X_t/t=Z_{1/t}$, where $Z_u\equiv u\,X_{1/u}$ is again a three-dimensional Bessel process. This infimum is thus the infimum of $Z$ after the time $1/t_1$, which is uniformly distributed between $0$ and $Z_{1/t_1}=x_1/t_1$, independently of $Z$ before that time, namely of $X$ on $[t_1,1]$~\cite{RevuzYor1999}. We thus set $y_0^-=U\,x_1/t_1$ and $y_0^+=y_0^-/(1-t_1)$, with $U$ uniform on $(0,1)$.

We then set $\zeta_\pm\equiv(\min_iy_i^\pm)^{2/3}$. Since the infima on different intervals are independent given the values of $X$ on the grid, the fractions of paths with $\zeta_->m$ and with $\zeta_+>m$ bracket $\Proba(\zeta>m)$ rigorously, up to statistical errors. Likewise, the probability of a bin $[m_1,m_2)$ of the density is bracketed by $\Proba(\zeta_-\geq m_1)-\Proba(\zeta_+\geq m_2)$ and $\Proba(\zeta_+\geq m_1)-\Proba(\zeta_-\geq m_2)$.

We use the grid $t_k=\frac12(k/n)^2$ and $t_{2n-k}=1-t_k$, for $k=0,\dots,n$, which is denser near the ends, where $p$ vanishes. On it, the relative gap $\delta_i^2/(4p)$ between the two linear bounds is of order $1/n^2$ throughout, so that the width of the bracket decreases as $1/n^2$. With $2n=400$ intervals and $2\times10^8$ paths, the width of the bracket on $\Proba(\zeta>m)$ is between $2\times10^{-7}$ and $7\times10^{-6}$ for $0.5\leq m\leq3.5$, at least four times smaller than the statistical error.

\section{Numerical evaluation of the exact formula}
\label{app:numerics}

To compute the probability $\Proba(\zeta>m)$ efficiently from the exact formula~\eqref{eq:exact}, we rewrite it as a series whose terms are evaluated with a simple recursion. The only remaining integral is available in standard Python packages. We compare this method with direct Gauss--Legendre quadrature of the integrals.

With the use of the defining differential equation of the Airy function, $\mathrm{Ai}''(x)=x\,\mathrm{Ai}(x)$, a shift of the integration variable and an integration by parts, Eq.~\eqref{eq:exact} can be transformed to the form
\be
\Proba(\zeta>m)=e^{-2\lambda^3/3}\sum_{n\geq1}e^{\lambda z_n}P_n(\lambda),
\label{eq:num-series}
\ee
where $\lambda\equiv2^{-2/3}m$, and where we define the terms $P_n(\lambda)$ in the above series as
\be
P_n(\lambda)\equiv-e^{\lambda z_n}+\frac{\lambda^2-z_n}{\mathrm{Ai}'(z_n)}\,I^{(n)}(\lambda),
\qquad
I^{(n)}(\lambda)\equiv\int_{z_n}^\infty du\,e^{\lambda u}\,\mathrm{Ai}(u).
\label{eq:num-Pn}
\ee
The integral $I^{(n)}(\lambda)$ can then be expanded in a power series in $\lambda$ as
\be
I^{(n)}(\lambda)=\sum_{k=0}^\infty\frac{\lambda^k}{k!}\,I^{(n)}_k,
\qquad
I^{(n)}_k\equiv\int_{z_n}^\infty du\,u^k\,\mathrm{Ai}(u).
\label{eq:num-moments}
\ee
One can show, using the differential equation of the Airy function, that for each $n$ the $I^{(n)}_k$ satisfy the recurrence equation
\be
I^{(n)}_k=-z_n^{k-1}\,\mathrm{Ai}'(z_n)+(k-1)(k-2)\,I^{(n)}_{k-3},
\label{eq:num-recurrence}
\ee
with the initial conditions $I^{(n)}_2=-z_n\,\mathrm{Ai}'(z_n)$, $I^{(n)}_1=-\mathrm{Ai}'(z_n)$ and $I^{(n)}_0=I^{(n)}(0)$. The initial condition for $k=0$ is given by the integral of $\mathrm{Ai}$, which can be written as an asymptotic expansion in $1/z_n$,
\be
I^{(n)}_0\sim1-\mathrm{Ai}'(z_n)\sum_{k=0}^\infty\frac{(3k)!}{3^k\,k!}\,\frac{1}{z_n^{1+3k}}.
\label{eq:num-I0}
\ee
If we use the initial conditions and truncate the above series for $I^{(n)}_0$ at the first order (so that $I^{(n)}_0=1-\mathrm{Ai}'(z_n)/z_n+r_1(z_n)$, where $r_1(z_n)$ is the first-order remainder), we can write the integral $I^{(n)}(\lambda)$ as
\be
I^{(n)}(\lambda)=\left[1+r_1(z_n)\right]e^{\lambda^3/3}-\mathrm{Ai}'(z_n)\sum_{k=0}^\infty\frac{(\lambda z_n)^k}{k!}\,J^{(n)}_k,
\label{eq:num-I-series}
\ee
where
\be
J^{(n)}_k\equiv\frac{1}{(k+1)(k+2)}\sum_{j=0}^{\lfloor k/3\rfloor}\frac{1}{z_n^{1+3j}}\prod_{l=0}^{j}\left[(k+2-3l)(k+1-3l)\right].
\ee
The computation of the series is performed by summing the terms $T^{(n)}_k\equiv(\lambda z_n)^kJ^{(n)}_k/k!$, using the recurrence relation
\be
T^{(n)}_k=\frac{1}{z_n}\,\frac{(\lambda z_n)^k}{k!}+\frac{\lambda^3}{k}\,T^{(n)}_{k-3},
\ee
with the initial conditions $T^{(n)}_0=1/z_n$, $T^{(n)}_1=\lambda$ and $T^{(n)}_2=\lambda^2z_n/2$. The exact remainder $r_1(z_n)$ is given by
\be
r_1(z_n)=\int_0^{|z_n|}du\,\mathrm{Ai}(-u)-\frac23+\frac{\mathrm{Ai}'(z_n)}{z_n}.
\label{eq:num-r1}
\ee
For $|z_n|\lesssim30$, we evaluate the integral with the function \texttt{itairy} of \texttt{scipy.special}. For larger $|z_n|$, this evaluation is limited by round-off, so we use the next terms of the asymptotic series~\eqref{eq:num-I0}, whose accuracy increases with $|z_n|$. We truncate the series over $k$ in Eq.~\eqref{eq:num-I-series} at $k_{\max}=200$, which is sufficient for $\lambda\lesssim5$. Since the accuracy of the truncated series deteriorates with growing $|z_n|$, we sum only the modes with $\lambda|z_n|\leq(k_{\max}-10)/e$, i.e.\ $n\lesssim n_{\max}=\frac{2}{3\pi}\left[(k_{\max}-10)/(e\lambda)\right]^{3/2}$. This is a rather conservative bound.

We compared the above method of evaluating the series~\eqref{eq:num-series}, based on the Taylor expansion, with a more direct numerical evaluation of the integral in Eq.~\eqref{eq:num-Pn}. The integral $I^{(n)}(\lambda)$ can be divided into two regions,
\begin{equation}
I^{(n)}(\lambda)=\int_{z_n}^0du\,e^{\lambda u}\,\mathrm{Ai}(u)+\int_0^\infty du\,e^{\lambda u}\,\mathrm{Ai}(u),
\end{equation}
where the second term can be evaluated analytically as
\be
\int_0^\infty du\,e^{\lambda u}\,\mathrm{Ai}(u)=e^{\lambda^3/3}\left(1-\frac{\sqrt3}{6\pi}\left[\Gamma\Big(\frac23\Big)\,\Gamma\Big(\frac13,\frac{\lambda^3}{3}\Big)+\Gamma\Big(\frac13\Big)\,\Gamma\Big(\frac23,\frac{\lambda^3}{3}\Big)\right]\right),
\ee
using the incomplete gamma function $\Gamma(a,z)\equiv\int_z^\infty dt\,e^{-t}t^{a-1}$. The remaining integral is then computed numerically by Gauss--Legendre quadrature.

Regardless of the method used to evaluate the $P_n(\lambda)$, the terms in Eq.~\eqref{eq:num-series} are dominated by an alternating contribution and are damped only by $e^{\lambda z_n}$, so that about $\lambda^{-3/2}$ terms are needed. We therefore use the Aitken method~\cite{Aitken1926} to accelerate the convergence of the partial sums.
The probability density of $\zeta$, $-d\Proba(\zeta>m)/dm$, can be obtained by numerical differentiation (with the routine \texttt{numpy.gradient}); alternatively, the same procedure (series or quadrature, with the Aitken acceleration) can be applied to the analytical derivative of Eq.~\eqref{eq:num-series} with respect to $m$. The resulting density is compared with the Monte Carlo data in Fig.~\ref{fig:exact-vs-MC}.

The series and the quadrature agree, for the density, with a relative difference of about $10^{-5}$ for $\lambda\gtrsim0.02$, and of about $10^{-7}$ for $0.4\lesssim\lambda\lesssim4.8$. For a single value of $\lambda$, the series method (implemented in \texttt{numba}) is two orders of magnitude faster than the vectorized quadrature (\texttt{numpy}). For $\lambda\lesssim6\times10^{-3}$, it also uses about one order of magnitude less memory in our implementation. For $\lambda\gtrsim0.02$, the peak memory plateaus, and the series method uses about twice as much memory as the quadrature.

\bibliographystyle{unsrtnat}
\bibliography{references}

\end{document}